\documentclass[sigconf,screen,nonacm]{acmart}

\usepackage{listings}
\DeclareCaptionType{listing}[Listing][List of Listings]
\usepackage{subcaption}
\DeclareCaptionSubType[alph]{listing}
\usepackage{array}
\usepackage{longtable}
\usepackage{placeins}
\usepackage{needspace}
\usepackage{xcolor}
\graphicspath{{figures/}}

\definecolor{codegray}{HTML}{6b6a65}
\definecolor{rulegray}{HTML}{c3c2b7}
\definecolor{kw}{HTML}{1f4e9c}
\definecolor{builtin}{HTML}{7a3e9d}
\definecolor{str}{HTML}{1a7a3c}
\definecolor{hlbg}{HTML}{eaf1fb}
\definecolor{hlrule}{HTML}{2266c4}
\lstdefinestyle{code}{language=Python, basicstyle=\scriptsize\ttfamily, columns=fullflexible, keepspaces=true,
  breaklines=true, numbers=left, firstnumber=1, stepnumber=1, numberblanklines=true,
  numberstyle=\tiny\color{codegray}, numbersep=4pt, xleftmargin=1.8em,
  keywordstyle=[1]{\bfseries\color{kw}}, keywordstyle=[2]{\color{builtin}}, stringstyle=\color{str},
  commentstyle=\color{codegray}, showstringspaces=false}
\newcommand{\hlrow}{\smash{\makebox[0pt][l]{\hspace{-3pt}%
  {\color{hlrule}\rule[-0.34\baselineskip]{1.1pt}{1.215\baselineskip}}%
  {\color{hlbg}\rule[-0.34\baselineskip]{\dimexpr\linewidth+1.9pt\relax}{1.215\baselineskip}}}}}
\lstdefinestyle{best}{style=code, moredelim=**[is][\hlrow]{@<}{>@}}
\lstdefinestyle{profile}{basicstyle=\tiny\ttfamily, columns=fullflexible, keepspaces=true, breaklines=true, numbers=none,
  frame=single, rulecolor=\color{rulegray}, framesep=3pt}

\newcommand{\wl}[1]{\textnormal{\texttt{\def\_{\textunderscore\allowbreak}#1}}}

\makeatletter
\renewcommand\orcid[1]{\unskip\ignorespaces
  \expandafter\gdef\csname typeset@author\the\num@authors\endcsname##1{%
    \href{https://orcid.org/#1}{\textcolor{ACMDarkBlue}{##1}}}}
\makeatother

\begin{document}

\title[Do Execution Profiles Help LLMs Optimize Code?]{Do Execution Profiles Help LLMs Optimize Code? A Controlled Study with Open-Weight Models}

\author{Nafis Tahmid}
\authornote{Equal contribution.}
\authornote{Corresponding author.}
\email{ntahmid@cse.buet.ac.bd}
\orcid{0009-0007-6068-8563}
\affiliation{%
  \institution{Bangladesh University of Engineering and Technology}
  \city{Dhaka}
  \country{Bangladesh}}

\author{Mohammad Sadat Hossain}
\authornotemark[1]
\email{sadat@cse.buet.ac.bd}
\orcid{0009-0003-3735-7046}
\affiliation{%
  \institution{Bangladesh University of Engineering and Technology}
  \city{Dhaka}
  \country{Bangladesh}}

\author{Rifat Shahriyar}
\email{rifat@cse.buet.ac.bd}
\orcid{0000-0001-9540-315X}
\affiliation{%
  \institution{Bangladesh University of Engineering and Technology}
  \city{Dhaka}
  \country{Bangladesh}}

\renewcommand{\shortauthors}{Tahmid, Hossain, and Shahriyar}

\begin{abstract}
  Large language models (LLMs) can optimize code by identifying inefficient operations and generating faster alternatives. Scalene, a Python performance profiler, identifies costly operations by showing where execution time is spent. We develop a benchmark and evaluation framework to examine when profiling improves optimization, including when models can revise earlier attempts using execution feedback. Six open-weight models optimize 20 Python functions with bottlenecks that are apparent or hidden in the source, and with either one principal optimization target (single-issue) or several interconnected stages (multi-issue). Across 7,200 calls, we compare independent rewrites with successive revisions, with and without profiles, using correctness tests and controlled performance measurements. Providing the original profile did not measurably improve independent rewrites. During iterative optimization, updated profiles improved speed by 1.20$\times$ for hidden bottlenecks (95\% CI 1.08--1.33). Feedback increased correctness by 11 percentage points. Across all conditions, multi-issue workloads had lower correctness and smaller speedups.
\end{abstract}


\hypersetup{urlcolor=black}
\maketitle
\hypersetup{urlcolor=ACMDarkBlue}

\section{Introduction}
\label{sec:intro}

Python is widely used for data processing, scientific computing, and software development, but improving its performance often requires considerable effort. Developers often use profilers to identify costly operations, rewrite the code, and verify that the changes preserve its original behavior. Scalene~\cite{berger2023scalene}, for example, reports execution time at the source-line level, separating Python execution from native code and system time while tracking memory allocation and copying. Large language models (LLMs) offer opportunities to automate this process by generating candidate optimizations. Recent work has explored using Scalene with locally run open-weight LLMs to suggest code improvements~\cite{hasan2025open}. However, it remains unclear how much profiling helps models produce faster code, particularly when they can already recognize inefficient operations from the source alone.

Prior research has explored several approaches to LLM-based code optimization. Models have learned performance-improving edits from pairs of slow and fast C/C++ submissions to competitive programming problems~\cite{shypula2024pie,chen2024supersonic}. Other methods search over candidate rewrites~\cite{gao2025searchbased}, retrieve known inefficiency patterns~\cite{garg2025rapgen}, or refine code using runtime or profiling feedback~\cite{peng2025perfcodegen,purschke2025speedgen}. EffiLearner~\cite{cui2024effilearner} feeds line-level execution-time and memory profiles back to the model, while Mercury~\cite{du2024mercury} provides a benchmark for evaluating code efficiency. Related studies combine LLMs with compilers~\cite{cummins2025llmcompiler,taneja2025llmvectorizer,wang2025reductive}, a line of work surveyed by Zhang et al.~\cite{zhang2026compilerstack}, compare LLM optimizations with optimizing and auto-parallelizing compilers~\cite{romerorosas2025should,yadav2025parallelization}, or fine-tune LLMs with performance feedback to generate faster HPC code~\cite{nichols2026performancealigned}. Although these studies demonstrate the potential of LLM-based optimization, systems that incorporate runtime or line-level profiles~\cite{hasan2025open,cui2024effilearner,peng2025perfcodegen,purschke2025speedgen} bundle profiling with iterative refinement or retrieval, without isolating what profiling contributes beyond the source code, how its value depends on hotspot visibility, or whether feedback loops outperform independent sampling at the same model-call budget.

The usefulness of profiling may depend on how clearly the source reveals its performance problems. Some costs are apparent, such as repeated comparisons in nested sorting loops, while others are hidden in seemingly inexpensive operations, such as appending to a growing string. A profile may be particularly useful in the latter case or after an earlier optimization removes the main bottleneck. Execution feedback introduces another question: whether refining code over successive model calls is more effective than generating independent rewrites. Methods such as Self-Refine~\cite{madaan2023selfrefine} use successive calls. Comparing them fairly with independent sampling requires the same number of calls, and the unbiased pass@$k$ estimator~\cite{chen2021codex} makes this comparison computable for any budget. Reliable evaluation also requires careful correctness testing, since generated code may pass the inputs seen during generation and fail on others. Timing has its own pitfalls: seemingly harmless changes to the experimental setup can bias measurements~\cite{mytkowicz2009wrong,curtsinger2013stabilizer}, and run-to-run variation requires statistically rigorous repetition~\cite{georges2007statistically,kalibera2013rigorous}.

We developed a benchmark and evaluation framework to examine these questions. The benchmark contains 20 Python functions, including 12 with visible performance hotspots and eight with hidden hotspots. It also distinguishes single-issue workloads with one principal optimization target from multi-issue workloads requiring coordinated changes across processing stages. Six open-weight LLMs generated rewrites under four conditions combining the presence or absence of a Scalene profile with independent sampling or a six-call execution-feedback loop. The loops used validation results, execution times, and the current best code to guide subsequent attempts, with refreshed profiles when profiling was enabled. This design separates profiling from execution feedback and compares iterative optimization with independent sampling. Each rewrite was first checked against the original's behavior on the inputs used during generation, and then on separate held-out inputs that never entered the prompts. Correct rewrites were timed against the originals through repeated executions in fresh processes on a separate machine.

Across 7,200 model calls, providing the original profile did not measurably improve independent rewrites. However, profiling improved speed by 1.20$\times$ for hidden-hotspot workloads in feedback loops (95\% confidence interval 1.08--1.33), with no comparable improvement for visible hotspots. The gain did not depend on any single model or workload. At the same six-call budget, execution feedback improved correctness by 11 percentage points without a measurable improvement in speed. Workload complexity also mattered: the best of six independent samples achieved speedups of 46--83$\times$ on single-issue workloads, compared with 3.3--4.9$\times$ on multi-issue workloads, which were also more difficult to rewrite correctly. These findings suggest that profiling can guide successive optimizations of hidden hotspots, while feedback helps models repair incorrect rewrites. Our benchmark and evaluation framework provide a basis for extending these comparisons to larger programs, more capable models, and other optimization strategies. The benchmark, prompts, outputs, timings and analysis code are made available.\footnote{\url{https://anonymous.4open.science/r/llm-scalene-profiling-558F}}

\section{Benchmark Design and Validation}
\label{sec:benchmark}

We built a benchmark of 20 Python workloads (Table~\ref{tab:benchmarks}) to examine when performance profiles provide information beyond what is apparent from the source code. Each workload is a single function with type-annotated parameters, deterministic output and a seeded input generator. The functions differ in how clearly their source reveals the expensive work and in whether they contain one or several performance problems.

A function may contain several loops and library calls, but these need not contribute equally to its run time. To identify the costly parts, we collected \emph{line profiles} with Scalene 1.5.55~\cite{berger2023scalene}. Scalene periodically observes which code is running and uses those observations to estimate the time attributable to individual source lines. Work performed inside a library call is attributed to the source line that invokes it.

Each function has three input sizes: small (S), main (M) and large (L), listed in Table~\ref{tab:inputs} in Appendix~\ref{app:input-validation}. S supports correctness checks and shows when setup costs matter on small inputs. M provides enough work for profiling and the primary speed measurements. L tests whether improvements persist as the input grows.

Profiling was performed using the M input of each function. Within a single Scalene session, the function was executed repeatedly on the same input, with each execution finishing before the next began, until the accumulated execution time, measured with the profiler active, reached at least three seconds. Since Scalene estimates line-level execution time through periodic sampling, this minimum observation period provides more opportunities to collect samples, particularly for functions having smaller execution times. The measurements from all executions were combined into a single profile, and each line's percentage of execution time (Listing~\ref{lst:hotspot-examples} and Appendix~\ref{app:profiling}) was calculated by dividing its accumulated time estimate by the total time attributed to the function. For processing stages spanning multiple lines, the estimates for those lines were summed. These profiling sessions serve only to attribute time to source lines; run times used to compare speed are measured separately, without the profiler. Appendix~\ref{app:profiling} describes the profiling procedure and calculations in detail.

\begin{table*}[t]
    \centering
    \caption{Benchmark functions, bottlenecks and fastest correct rewrites. All speedups are at M; \emph{Median} is across correct samples and loop results. Conditions combine P0/P1 (without/with profile) and F0/F1 (independent sample/feedback loop, with the producing call in parentheses). Appendix~\ref{app:workloads} shows each rewrite next to the original.}
    \label{tab:benchmarks}
    \footnotesize
    \begin{tabular}{@{}l l >{\raggedright\arraybackslash}p{0.20\textwidth} >{\raggedright\arraybackslash}p{0.265\textwidth} r l r@{}}
\toprule
 & & & \multicolumn{3}{c}{Fastest correct rewrite} & \\
\cmidrule(lr){4-6}
Workload & Issues & Where the original spends its time & What it changed & Speedup & Setting, model & Median \\
\midrule
\multicolumn{7}{@{}l}{\emph{Visible hotspot}} \\
\wl{sum\_of\_squares} & single & a Python loop adds squares & NumPy dot product of an array from \texttt{np.fromiter} & 2.3 & P1F1 (call 6), Gemma 4 & 1.9 \\
\wl{bubble\_sort} & single & nested compare-and-swap loops & \texttt{np.sort} instead of the bubble-sort loops & 4,570 & P0F1 (call 6), GLM-4.7-Flash & 3,517 \\
\wl{matrix\_multiply} & single & a triple loop over elements & \texttt{np.dot} instead of the triple loop & 141 & P0F1 (call 5), GLM-4.7-Flash & 139 \\
\wl{prime\_sieve} & single & trial division of every candidate & NumPy sieve over odd numbers instead of trial division & 660 & P0F1 (call 3), Gemma 4 & 473 \\
\wl{fibonacci\_sum} & single & an exponential recursion & one loop using $\sum_{i<n} F_i = F_{n+1}-1$ & 104,154 & P0F0, Gemma 4 & 63,076 \\
\wl{naive\_string\_search} & single & a slice compared at every position & repeated \texttt{str.find}, keeping overlapping matches & 231 & P0F1 (call 1), Muse Glimmer & 225 \\
\wl{monte\_carlo\_pi} & single & a Python loop over points & NumPy test after a cheap copy (\texttt{array}, \texttt{np.frombuffer}) & 2.4 & P0F1 (call 5), gpt-oss & 1.6 \\
\wl{repeated\_hashing} & single & native SHA-256 calls (control) & (control) local name for the hash function & 1.0 & P0F0, Qwen3.8 & 1.0 \\
\wl{data\_pipeline} & multi & per-character string building, grouping & one pass with string methods; keeps the selection sort & 2.7 & P1F1 (call 1), Gemma 4 & 2.0 \\
\wl{matrix\_stats} & multi & nested loops for sums and scaling & reshape and broadcasting for all three stages & 6.8 & P1F1 (call 4), Muse Glimmer & 5.6 \\
\wl{graph\_bfs\_paths} & multi & breadth-first search with \texttt{list.pop(0)} & integer nodes, a \texttt{deque}, no summary strings & 3.5 & P0F1 (call 6), Muse Glimmer & 1.4 \\
\wl{particle\_simulation} & multi & an all-pairs distance loop & row-wise NumPy over half the pairs, squared distances & 43.8 & P0F1 (call 4), Muse Glimmer & 19.6 \\
\multicolumn{7}{@{}l}{\emph{Hidden hotspot}} \\
\wl{dedupe\_events} & single & a membership test scans a growing list & a \texttt{set} of seen keys, canonical names computed once & 740 & P0F1 (call 4), gpt-oss & 691 \\
\wl{rolling\_median} & single & a helper sorts every window & NumPy windows and \texttt{np.partition} instead of sorting & 16.0 & P1F1 (call 2), Muse Glimmer & 5.3 \\
\wl{stack\_frames} & single & \texttt{np.vstack} copies the array per frame & one array instead of \texttt{np.vstack}, in-place NumPy & 218 & P1F1 (call 6), Muse Glimmer & 201 \\
\wl{build\_report} & single & \texttt{+=} on a dict entry copies the text & joined lines, one fixed format string, NumPy total & 63.5 & P1F1 (call 2), Muse Glimmer & 38.6 \\
\wl{inventory\_report} & multi & a generator scans the catalog per order & a \texttt{dict} keeping the first price, one pass for totals & 74.7 & P1F0, Muse Glimmer & 72.3 \\
\wl{sessionize} & multi & list concatenation copies each session & whole function in NumPy (\texttt{lexsort}, \texttt{bincount}) & 9.1 & P1F1 (call 3), Muse Glimmer & 3.1 \\
\wl{feature\_transform} & multi & \texttt{np.vectorize} calls Python per element & masks instead of \texttt{np.vectorize}, \texttt{np.searchsorted} bins & 4.9 & P1F1 (call 3), Gemma 4 & 4.2 \\
\wl{parse\_log\_window} & multi & \texttt{datetime.strptime} on every line & split and zero-pad timestamps instead of \texttt{datetime} & 14.3 & P1F1 (call 4), Gemma 4 & 1.2 \\
\bottomrule
\end{tabular}

\end{table*}

\subsection{Hotspot Visibility}

A \emph{hotspot} is a part of a function that accounts for a large share of its execution time. We call it \emph{visible} when the source directly exposes the costly work. In \wl{bubble\_sort}, nested loops repeatedly compare and swap elements (Listing~\ref{lst:hotspot-bubble-sort}, lines~4--7). The profile attributes almost all execution time to lines~6--7. The source and the measurements therefore identify the same sorting work.

A \emph{hidden} hotspot occurs when a compact expression or familiar-looking call conceals substantial work, sometimes beside more conspicuous code that costs little. In \wl{build\_report}, appending text to a dictionary entry copies the report accumulated so far on every row (Listing~\ref{lst:hotspot-build-report}, line~6). The profile attributes all measured time to this line. The header loop in lines~8--11 receives no measurable time. The profile exposes the copying cost that the conspicuous header loop seems to obscure.

Models receive the complete function with or without a profile. A visible pattern may suggest an optimization from the source alone. For hidden hotspots, the profile supplies evidence about where time is spent. However, the prompts (Appendix~\ref{app:prompts}) do not identify workloads as visible or hidden.

\begin{listing}[!t]
    \begingroup
\lstset{style=code,basicstyle=\scriptsize\ttfamily\linespread{0.9}\selectfont,xleftmargin=1.0em,numbersep=3pt,
  aboveskip=2pt,belowskip=2pt}
\begin{minipage}{\columnwidth}
\small
\subcaption{Visible hotspot, single issue: \wl{bubble\_sort}}\label{lst:hotspot-bubble-sort}
\begin{lstlisting}
def bubble_sort(arr: list[int]) -> list[int]:
    arr = arr[:]
    length = len(arr)
    for i in range(length):
        for j in range(0, length - i - 1):
            if arr[j] > arr[j + 1]:
                arr[j], arr[j + 1] = arr[j + 1], arr[j]
    return arr
\end{lstlisting}
Comparisons: 31\% (line 6); swaps: 69\% (line 7).
\end{minipage}
\par\smallskip
\begin{minipage}{\columnwidth}
\small
\subcaption{Hidden hotspot, single issue: \wl{build\_report}}\label{lst:hotspot-build-report}
\begin{lstlisting}[firstnumber=1]
def build_report(rows: list[tuple[str, int, float]]) -> str:
    state = {"text": "", "count": 0, "total": 0.0}
    for name, qty, price in rows:
        state["count"] += 1
        state["total"] += qty * price
        state["text"] += f"{name:<12}{qty:>6}{price:>10.2f}\n"
    header = ""
    for column in ("item", "qty", "price"):
        for ch in column:
            header += ch.upper()
        header += "\t"
\end{lstlisting}
Append: 100\% (line 6); header: no measurable time (lines 8--11).
\end{minipage}
\par\smallskip
\begin{minipage}{\columnwidth}
\small
\subcaption{Visible hotspot, multiple issues: \wl{matrix\_stats}}\label{lst:hotspot-matrix-stats}
\begin{lstlisting}[firstnumber=1,belowskip=0pt]
def matrix_stats(flat_data: list[float], rows: int, cols: int) -> list[float]:
    matrix = []
    for i in range(rows):
        row = []
        for j in range(cols):
            row.append(flat_data[i * cols + j])
        matrix.append(row)
\end{lstlisting}
{\scriptsize\color{codegray}\hspace{1.8em}\ldots\ \textit{row sums omitted}\par}
\begin{lstlisting}[firstnumber=16,aboveskip=0pt]
    col_means = []
    for j in range(cols):
        s = 0.0
        for i in range(rows):
            s += matrix[i][j]
        col_means.append(s / rows)

    result = []
    for i in range(rows):
        for j in range(cols):
            if row_sums[i] != 0 and col_means[j] != 0:
                result.append(matrix[i][j] / row_sums[i] * col_means[j])
            else:
                result.append(0.0)
\end{lstlisting}
Construction: 28\% (lines 3--7); column means: 33\% (lines 17--21); scaling: 36\% (lines 24--29).
\end{minipage}
\par\smallskip
\begin{minipage}{\columnwidth}
\small
\subcaption{Hidden hotspot, multiple issues: \wl{sessionize}}\label{lst:hotspot-sessionize}
\begin{lstlisting}[firstnumber=1,belowskip=0pt]
def sessionize(clicks: list[tuple[int, int, str]], gap: int) -> list[tuple[int, int, int, str]]:
    ordered = sorted(clicks, key=lambda c: (c[0], c[1]))
\end{lstlisting}
{\scriptsize\color{codegray}\hspace{1.8em}\ldots\par}
\begin{lstlisting}[firstnumber=5,aboveskip=0pt]
    for user, ts, page in ordered:
        if current and (user != current[-1][0] or ts - current[-1][1] > gap):
            sessions.append(current)
            current = []
        current = current + [(user, ts, page)]
    if current:
        sessions.append(current)
\end{lstlisting}
Copying: 63\% (line 9); sorting: 25\% (line 2).
\end{minipage}
\endgroup

    \caption{Examples of the four workload types, with time shares from profiling at M. Line numbers match the originals in Appendix~\ref{app:workloads}; dots mark omitted code.}\label{lst:hotspot-examples}
\end{listing}

\subsection{Single- and Multi-Issue Workloads}

Workloads also differ in whether optimization involves a single performance problem or several interconnected stages. A \emph{single-issue} workload has one principal optimization target that can be addressed independently. For example, in \wl{bubble\_sort}, the comparisons and swaps (Listing~\ref{lst:hotspot-bubble-sort}, lines~6--7) are part of the same sorting algorithm. Similarly, in \wl{build\_report}, repeated string growth (Listing~\ref{lst:hotspot-build-report}, line~6) is the main performance problem. Although their hotspots differ in visibility, both workloads have a standalone optimization target.

In contrast, a \emph{multi-issue} workload contains several distinct performance problems across different processing stages. Optimizing such workloads requires addressing these problems while preserving consistency between stages and the function's overall behavior. For example, \wl{matrix\_stats} constructs a matrix and computes column means in separate loops (Listing~\ref{lst:hotspot-matrix-stats}, lines~3--7 and 17--21). A third loop scales the result (lines~24--29). The computational work in these loops is directly apparent from the source, making it a visible multi-issue workload. In \wl{sessionize}, sorting and repeated list concatenation are separate performance problems (Listing~\ref{lst:hotspot-sessionize}, lines~2 and 9). While sorting is explicit, the cost of list concatenation is less obvious because each concatenation copies the accumulated session. The profile reveals this hidden cost, making \wl{sessionize} a hidden multi-issue workload. In both cases, changes to individual stages must preserve the data and behavior expected by subsequent stages.

The benchmark includes 12 single-issue workloads, eight with visible hotspots (including \wl{repeated\_hashing}, a native-code SHA-256 negative control with little room for Python-level speedup) and four with hidden hotspots. The remaining eight are multi-issue workloads, evenly divided between visible and hidden hotspots.

\subsection{Test Inputs and Correctness Checks}
\label{sec:tests}

Each generated rewrite is evaluated against the \emph{original function}, which serves as the reference for both execution time and correctness. For performance measurement, the original and the rewrite are executed repeatedly on the same input, with each execution running in a fresh process. Their median execution times are then compared. The main input size (M) was chosen to target an execution time of 0.5--2 seconds for the original function, providing enough work for reliable timing without making repeated measurements too expensive. Once selected, the input sizes remained fixed throughout the experiments. The measured median execution times of the original functions at M range from 0.66 to 2.95 seconds (Table~\ref{tab:original-times}, Appendix~\ref{app:input-validation}).

A faster rewrite is useful only if it preserves the original function's behavior. Each model-generated rewrite therefore undergoes a series of checks. First, a \emph{static check} examines the generated code without executing it. The check permits NumPy and specified standard-library modules but rejects parallel execution and code that stores results between calls.

Rewrites that pass the static check are then tested on the main input (M) and a set of \emph{edge cases}. The edge cases include a separately generated small (S) input and 2--6 \emph{targeted cases} per workload. These targeted cases cover situations that the main input might not reveal, such as empty inputs, ties and duplicate values. Appendix~\ref{app:targeted-cases} describes the cases and their purposes.

For each test input, the rewrite's output is compared with that of the original function. The comparison checks values, Python types, output structure and ordering. Strings must match exactly, while floating-point values may differ within the specified tolerances (Appendix~\ref{app:input-validation}). Additional checks ensure that the rewrite does not modify its inputs and that repeated calls produce consistent results. A rewrite that passes all these checks is considered \emph{valid}. Because edge-case results can guide later model calls, a rewrite may come to handle those particular cases without handling the underlying behavior in general. The valid rewrites therefore undergo a separate evaluation using \emph{held-out tests}. These include newly generated S and L inputs and a separate set of 2--4 targeted cases per workload, distinct from those among the edge cases (Appendix~\ref{app:targeted-cases}). The held-out inputs and results never enter prompts or feedback. A rewrite is considered \emph{correct} only if it passes both the initial validation and the held-out tests.

\section{Experimental Setup and Evaluation}
\label{sec:design}

We evaluated six language models under different combinations of performance profiling and execution feedback to examine their effects on code optimization. Each generated rewrite was checked for correctness, and valid rewrites underwent additional testing on held-out inputs after generation. The correct rewrites were then timed on a separate machine to measure their performance relative to the original functions. This section describes the models, experimental conditions, generation and timing procedures, and measures used to compare the results.

\subsection{Models and Generation Settings}

We evaluated six open-weight models: Gemma~4 26B-A4B~\cite{model:gemma4}, Muse Glimmer 30B~\cite{model:muse}, Qwen3.8-27B~\cite{model:qwen38}, gpt-oss-20b~\cite{model:gptoss}, Devstral Small~2 24B~\cite{model:devstral2} and GLM-4.7-Flash 30B-A3B~\cite{model:glm47flash}. Gemma~4, gpt-oss and GLM-4.7-Flash are mixture-of-experts models with 3--4B active parameters. We use model family names from this point onwards. All ran through Ollama (Section~\ref{sec:hosts}), which stores the weights in 4-bit precision (Q4\_K\_M; MXFP4 for gpt-oss). We used each model's documented sampling settings (Appendix~\ref{app:settings}), a context of 16,384 tokens and a maximum output of 8,192 tokens. Reasoning was disabled where allowed and otherwise set to its lowest level; Devstral has no reasoning mode. These settings were kept fixed across the experimental conditions so that differences in the generated rewrites could be examined in relation to profiling and execution feedback.

\subsection{Profiling and Feedback Conditions}
\label{sec:design-loop}

We examined how performance profiles and execution feedback influence the ability of models to optimize code. The experiments varied whether models received a performance profile and whether they could refine their rewrites using feedback from previous attempts. For profiling, P0 provides only the source code, while P1 also provides a Scalene line profile showing where execution time is spent. For feedback, F0 generates each rewrite independently, whereas F1 allows the model to revise its code over six successive calls using feedback from earlier attempts. Combining these two factors gives four experimental conditions: P0F0, P1F0, P0F1 and P1F1. This design allows us to examine the effect of profiling both with and without execution feedback, and to assess whether feedback improves optimization compared with independent attempts.

All conditions use the same system message, which asks the model to produce a faster version of the given function while preserving its results and Python types. Only the standard library and NumPy are permitted, and the model must not use parallel execution. The complete prompts appear in Appendix~\ref{app:prompts}.

In the \emph{independent sampling} condition (F0), every call receives the original function. Under P1F0, it additionally receives the function's Scalene profile. The model does not see the code or results of other calls. We call each rewrite a \emph{sample}. We collected 12 samples for every model, workload and profile condition. The \emph{feedback loop} condition (F1) lets the model improve its code over six calls. We ran three loops for every model, workload and profile condition. The first call is the same as an independent attempt. Each rewrite then undergoes the initial validation (Section~\ref{sec:benchmark}). A valid rewrite is timed seven times against the current best version, initially the original, in interleaved order. It becomes the new best only if it is at least 5\% faster. Each later call receives the current best code, the outcome of the previous attempt with any error message, and the current best time relative to the original. The model can thus fix failed rewrites or improve on a faster one. Under P1F1, each call also includes a fresh Scalene profile of the current best code, so the model can see which costs remain after an accepted rewrite. Under P0F1, no profile is given.

Each feedback loop produces a single final rewrite, which we call the \emph{loop result}. If at least one rewrite was accepted, the loop returns the last accepted version. Otherwise, it returns the fastest valid rewrite, even if that rewrite is slower than the original or fails to meet the 5\% improvement threshold. If no valid rewrite was generated, the loop returns no result. A fair comparison between feedback loops and independent sampling requires the same budget of model calls. Since each loop uses six calls, we evaluate how often six independent attempts produce at least one correct rewrite and the speedup of the fastest correct rewrite among them. Rather than relying on a single group of six attempts, we estimate these outcomes by averaging over all possible groups of six drawn from the 12 independent samples. For the chance of a correct rewrite, this average is the unbiased pass@$k$ estimator of Chen et al.~\cite{chen2021codex}; we apply the same averaging to the speedup of the fastest correct rewrite. The same approach is applied to groups of one through five samples, allowing us to compare the two approaches as the number of model calls increases. Together, these conditions allow us to compare the effects of profiling and execution feedback while accounting for the number of model calls.

\subsection{Code Generation and Performance Measurement}
\label{sec:hosts}

Code generation and final performance measurement were carried out on separate machines. A machine with an NVIDIA Tesla V100-SXM2 GPU (32~GB) and a 32-core AMD EPYC 7532 processor handled model inference through Ollama~0.34.0, prompt preparation, Scalene profiling and initial validation as well as the execution-time measurements used to select improved rewrites (Section~\ref{sec:design-loop}). During the feedback loops, valid rewrites were compared with the current best version using seven interleaved executions of each to determine whether they met the 5\% improvement threshold. After generation, all code and logs were transferred to a different machine with an Intel Core i7-10700K processor (8 cores, 16 threads, 3.8~GHz base frequency) and 16~GB RAM, running Python 3.12.3 and NumPy 2.5.0 for held-out correctness testing and final performance measurement. Both the original functions and their rewrites were timed on this machine without profiling, and all reported speedups are based on these measurements. The only exception is Figure~\ref{fig:loop-speedup}, which uses the timings collected during the feedback loops in the GPU machine.

On the local machine, each correct rewrite was timed against its original function on the same input. Every run was a single function call in a freshly forked process. Frequency scaling and turbo boost remained enabled. Sometimes two or more rewrites of a workload had the same code and differed only in comments or whitespace. We timed only one of these identical rewrites and used its speedup for all of them.

The speed of a machine can change over time, so each rewrite should be compared with runs of the original made close in time. We therefore timed rewrites in blocks. Each block held several rewrites of one workload at one input size. It started and ended with ten runs of the original function. In between, each rewrite ran 15 times, followed by one run of the original. If the 95\% confidence interval of a rewrite's median was wider than $\pm$3\%, the rewrite ran 30 times instead. To save time, two blocks with different rewrites ran in parallel, each on its own physical core. All runs within a block used the same core, so each rewrite was timed on one core only. A rewrite's speedup was the median time of all original runs in its block divided by its own median time. If the medians of the first and last ten original runs differed by more than 3\%, the machine had drifted and the block was repeated (Section~\ref{sec:threats} discusses the 58 of 2,948 timings that never passed this drift check). All correct rewrites were timed at the main input size (M). We also measured each loop result and the fastest correct independent sample for every model, workload and profile condition at sizes S and L to examine whether the performance gains persisted across different input sizes.

\subsection{Correctness and Performance Measures}

We summarize speedups together with correctness, differently for the two feedback conditions. In the independent sampling condition (F0), each model produced 12 samples per workload and profile condition. From these, we compute two measures for a budget of $k$ calls, using the averaging over groups of $k$ samples described in Section~\ref{sec:design-loop}. \emph{pass@$k$} is the chance that at least one of the $k$ samples is correct. \emph{Best of $k$} is the speedup of the fastest correct sample among the $k$, counting only groups with at least one correct sample. In the feedback loop condition (F1), each loop returns one loop result. Here, we report the share of loop results that are correct and the geometric mean speedup of the correct ones. A rewrite is \emph{useful} if its speedup is at least $1.10\times$ and the 95\% interval of that speedup (from resampling its timing runs) lies above 1. A correct rewrite is \emph{harmful} if its speedup is below $0.95\times$.

Because speedups span orders of magnitude across workloads, we compare conditions within each model--workload pair first and then average across pairs, using geometric means of speedup ratios for speed and differences in rates for correctness. All condition-effect intervals are 95\% bootstrap intervals from 5,000 resamples of whole workloads, paired with sign-flip permutation tests over workload means and over model--workload pairs. Two comparisons, each on speed with the matching change in correctness, were planned before the experiments: profiling (P1 vs.\ P0) within each hotspot-visibility group, and the feedback loop against six independent samples. Comparisons of the loop with a single sample, splits by issue count, and analyses of return types and per-call dynamics are exploratory.

\section{Results}
\label{sec:results}

The evaluation covers 20 workloads, with 2,880 independent samples (F0) and 720 feedback loops (F1), split evenly between P0 and P1 (7,200 model calls in total). We examine how workload characteristics affect correctness and speed, whether profiling improves optimization, and how execution feedback compares with independent sampling at the same call budget. Comparisons between conditions use paired model--workload results, with 95\% confidence intervals and sign-flip tests. These comparisons help identify when profiling and execution feedback improve optimization and how their effects vary across different workload types.

\subsection{Workload Characteristics Shaped Correctness and Speed}
\label{sec:overview}

\begin{table*}[t]
    \centering
    \caption{Correctness and speed by workload type and condition. Speedups at M are geometric means. Within each profile setting, a model's results for a workload are included only if both F0 and F1 produced correct rewrites. \emph{Useful} is the percentage of model, workload and condition combinations with at least one correct rewrite whose fastest correct rewrite is useful. \emph{Harmful} is the percentage of correct samples and loop results that were harmful. \emph{Speedup vs.\ M} gives median S/M and L/M speedup ratios for rewrites measured at all three sizes. See Table~\ref{tab:results} for individual workloads.}
    \label{tab:outcomes}
    \resizebox{\textwidth}{!}{\begin{tabular}{l rr rr rr rr rr rr rr}
    \toprule
                              & \multicolumn{6}{c}{Correct (\%)}   & \multicolumn{4}{c}{Speedup at M ($\times$)} & \multicolumn{2}{c}{Rewrite impact (\%)}   & \multicolumn{2}{c}{Speedup vs.\ M}                                                                                                   \\
    \cmidrule(lr){2-7}\cmidrule(lr){8-11}\cmidrule(lr){12-13}\cmidrule(lr){14-15}
                              & \multicolumn{2}{c}{F0: one sample} & \multicolumn{2}{c}{F0: pass@6}              & \multicolumn{2}{c}{F1: loop}              & \multicolumn{2}{c}{F0: best of six} & \multicolumn{2}{c}{F1: loop} &    &      &      &                                              \\
    \cmidrule(lr){2-3}\cmidrule(lr){4-5}\cmidrule(lr){6-7}\cmidrule(lr){8-9}\cmidrule(lr){10-11}
    Workload type (workloads) & P0                                 & P1                                          & P0                                        & P1                                  & P0                           & P1 & P0   & P1   & P0   & P1   & Useful & Harmful & at S & at L \\
    \midrule
    Visible, single-issue (8) & 60                                 & 62                                          & 82                                        & 82                                  & 95                           & 93 & 82.9 & 69.7 & 85.4 & 68.5 & 81     & 4.7     & 0.90 & 1.05 \\
    Visible, multi-issue (4)  & 46                                 & 48                                          & 66                                        & 64                                  & 82                           & 76 & 4.31 & 4.93 & 4.47 & 4.75 & 96     & 1.6     & 0.92 & 1.05 \\
    Hidden, single-issue (4)  & 65                                 & 64                                          & 82                                        & 80                                  & 78                           & 85 & 46.3 & 74.3 & 61.0 & 83.8 & 94     & 1.2     & 0.36 & 1.88 \\
    Hidden, multi-issue (4)   & 18                                 & 20                                          & 42                                        & 40                                  & 60                           & 56 & 3.40 & 3.33 & 2.90 & 3.34 & 91     & 3.1     & 0.99 & 1.01 \\
    \midrule
    All workloads (20)        & 50                                 & 51                                          & 71                                        & 70                                  & 82                           & 81 & 28.5 & 31.7 & 30.5 & 32.1 & 88     & 3.1     & 0.86 & 1.08 \\
    \bottomrule
\end{tabular}
}
\end{table*}

The number of performance issues in a workload affected how often models produced correct rewrites (Table~\ref{tab:outcomes}). For single-issue workloads, 60--65\% of independent samples (F0) were correct, regardless of whether the hotspot was visible or hidden. Correctness was lower for multi-issue workloads, reaching 46--48\% for visible hotspots and only 18--20\% for hidden hotspots. With six calls, correctness increased under both independent sampling (F0, pass@6) and feedback loops (F1), although hidden multi-issue workloads remained the lowest.

\begin{figure}[t]
    \centering
    \includegraphics[width=\columnwidth]{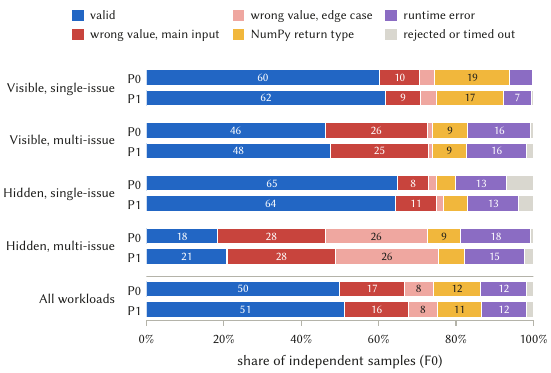}
    \Description{Horizontal stacked bar chart with ten bars: each workload type (visible or hidden hotspot, single or multiple issues) and all workloads, without (P0) and with (P1) a profile. Each bar divides the independent samples into valid, wrong value on the main input, wrong value on an edge case, NumPy return type, runtime error, and rejected or timed out. Valid samples make up 60 to 65 percent for single-issue types, 46 to 48 percent for visible multi-issue and 18 to 21 percent for hidden multi-issue workloads, where wrong values dominate. P0 and P1 bars look alike.}
    \caption{Initial validation outcomes for independent samples (F0), by workload type and profile condition. Values are percentages. Wrong values include incorrect strings or ordering; NumPy return-type errors indicate a NumPy scalar returned instead of a Python number.}

    \label{fig:failures}
\end{figure}

The types of failures help explain these differences (Figure~\ref{fig:failures}). Among independent samples (F0), rewrites of single-issue workloads often computed the correct value but violated a requirement of the original function. The most common failure was returning a NumPy scalar instead of a Python number (Listing~\ref{lst:type-failure}, appendix). Multi-issue rewrites, in contrast, more often produced incorrect values, with about a quarter failing on the main input M. For hidden multi-issue workloads, edge-case tests rejected another quarter of samples, on input conditions not covered by M. Providing a profile had little effect on these failure rates.

The held-out tests (Section~\ref{sec:tests}) confirmed that nearly all valid rewrites were correct. Only 12 of 1,620 distinct valid rewrites, from F0 and F1 together, failed these additional tests. Two contained errors that the earlier tests had missed. The remaining ten were rewrites of \wl{stack\_frames} that performed the same calculation in a different order (Appendix~\ref{app:heldout}). Since validity and correctness differed very little, the following analyses focus on correctness.

\begin{figure}[t]
    \centering
    \includegraphics[width=\columnwidth]{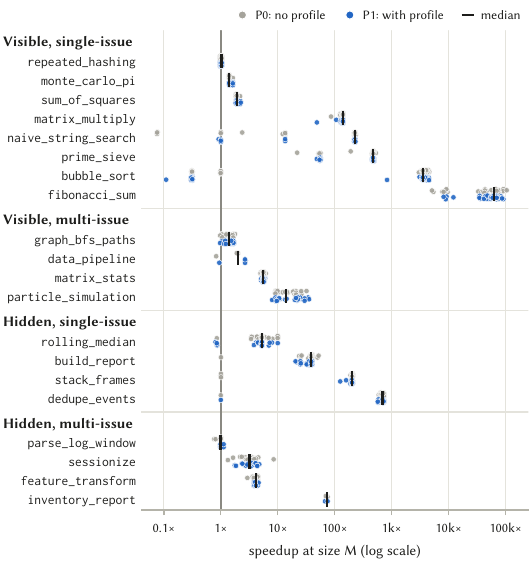}
    \Description{Dot plot with one row per workload, grouped under the four workload types, against a logarithmic speedup axis from 0.1 to 100,000 times. Each dot is one correct independent sample, grey without a profile and blue with one, and a black tick marks each workload's median. Medians range from about 1 times for repeated_hashing and parse_log_window to tens of thousands of times for fibonacci_sum; multi-issue workloads stay below about 100 times. Grey and blue dots overlap for most workloads.}
    \caption{Speedup at M of correct independent samples (F0), by workload type. Each dot represents one sample; black ticks mark workload medians. Values below 1$\times$ indicate slower rewrites.}

    \label{fig:swarm}
\end{figure}

Single-issue workloads also achieved much larger speedups than multi-issue workloads (Table~\ref{tab:outcomes}). The best of six independent samples (F0) achieved speedups of 46--83$\times$ on single-issue workloads, compared with 3.3--4.9$\times$ on multi-issue workloads. Feedback loops (F1) showed a similar pattern, with speedups of 61--85$\times$ and 2.9--4.8$\times$, respectively. In a single-issue workload, one change can remove most of the execution cost. Multi-issue workloads have several costly stages, requiring coordinated changes that preserve downstream behavior while addressing multiple performance problems.

Speedups nevertheless varied widely between correct rewrites of the same workload (Figure~\ref{fig:swarm}). For example, correct independent samples of \wl{bubble\_sort} ranged from 0.11$\times$ to 4,554$\times$. Thus, workload characteristics influenced the potential gains, while the particular optimization determined how much improvement a rewrite achieved.

Among combinations of model, workload, profile and feedback condition that produced at least one correct rewrite, 88\% yielded a useful fastest rewrite (taking the fastest correct sample in F0 and fastest correct loop result in F1). Only 3.1\% of correct samples and loop results were harmful (Table~\ref{tab:outcomes}). Most combinations without a useful rewrite involved the control workload \wl{repeated\_hashing}, whose execution time is dominated by SHA-256 operations in native library code. These operations leave little opportunity for improvement through Python-level changes. We measured every loop result and the fastest correct independent sample for each model, workload and profile condition at S and L. Speedups were generally similar across input sizes. The main exception was hidden single-issue workloads, where the gains increased substantially for larger inputs (Table~\ref{tab:outcomes}).

\subsection{Profiling Helped Hidden Hotspots During Iterative Optimization}
\label{sec:profile}

\begin{figure*}[t]
    \centering
    \includegraphics[width=\textwidth]{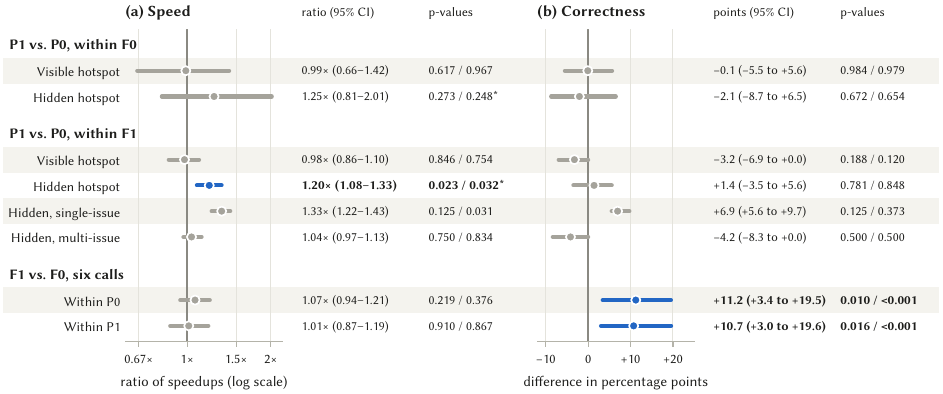}
    \Description{Forest plot in two panels with nine rows in three groups: the profile effect within independent sampling (F0), the profile effect within feedback loops (F1), and F1 against F0. Panel (a) shows ratios of speedups on a logarithmic axis around 1 times; panel (b) shows differences in correctness in percentage points around 0. Each row has a point estimate, a 95 percent interval, and its values and two p-values as text. Highlighted in blue are the hidden-hotspot row within F1 in panel (a), at 1.20 times, and both F1-against-F0 rows in panel (b), at plus 11.2 and plus 10.7 points. The hidden single-issue row within F1, at 1.33 times, has an interval above 1 but stays grey because its workload-level p-value is 0.125. In panel (b), the same row, at plus 6.9 points, also lies above 0 and stays grey for the same reason. All other intervals include no effect.}
    \caption{Profiling and feedback effects at six calls: (a) speedup ratios and (b) correctness differences in percentage points. Bars show 95\% confidence intervals from resampling workloads. Sign-flip $p$-values are ordered by workload and model--workload pair; $^\ast$ marks one-sided tests. Intervals highlighted in blue exclude no effect and have both $p$-values below 0.05.}

    {%
        \phantomsubcaption\label{fig:effects-speed}\phantomsubcaption\label{fig:effects-correctness}}
    \label{fig:effects}
\end{figure*}

The benefit of profiling depended on how models generated their rewrites and whether the hotspot was visible or hidden (Figure~\ref{fig:effects}). We compared results with profiling (P1) against those without profiling (P0) for the same model and workload. The differences were then combined across model--workload pairs.

Figure~\ref{fig:effects} shows the effects on speed and correctness, along with their 95\% confidence intervals. We also used sign-flip tests to assess the significance of these differences. The test over workloads treats each workload as one unit but has little power when a group has few workloads. The test over model--workload pairs has more power, because it counts each model's result separately. An effect is reliable when both tests agree. The tests of the profile effect on the speed of hidden-hotspot workloads are one-sided, because our planned hypothesis was that profiles help there; all other tests are two-sided. Appendix~\ref{app:tests} gives all test results and checks that leave out one model or workload.

Under independent sampling (F0), providing the original function's profile did not measurably improve correctness or speed (Figure~\ref{fig:effects}, top rows). For visible hotspots, the best of six samples achieved nearly identical speedups with and without profiling (0.99$\times$). Hidden hotspots showed a larger difference of 1.25$\times$, but the confidence interval was wide (0.81--2.01; one-sided $p = 0.273$ across workloads and $p = 0.248$ across pairs). Among the eight hidden-hotspot workloads, two gained more than 10\% with profiling, while two lost more than 10\% (Table~\ref{tab:hidden-workloads}, appendix). Thus, the profile provided no consistent advantage when models generated independent rewrites.

In feedback loops (F1), however, profiling improved speed for hidden-hotspot workloads. The loop results were 1.20$\times$ faster with profiles (95\% confidence interval 1.08--1.33; one-sided $p = 0.023$ across workloads and $p = 0.032$ across model--workload pairs). Of the eight hidden-hotspot workloads, seven had at least one model with a correct loop result both with and without a profile. Five gained more than 10\% with profiling, and none lost more than 10\% (Table~\ref{tab:hidden-workloads}). We also left out one model or one workload at a time and recomputed the mean. It stayed between 1.12$\times$ and 1.28$\times$, so the gain did not depend on any single model or workload (Table~\ref{tab:loo}). However, two of the six models, Qwen3.8 and gpt-oss, did not gain (Table~\ref{tab:hidden-models}).

The gain came mainly from hidden single-issue workloads, an exploratory split (Figure~\ref{fig:effects}). Profiling improved their speed by 1.33$\times$ (95\% confidence interval 1.22--1.43), and all four of these workloads gained. With only four workloads, however, a two-sided sign-flip test over workloads cannot fall below $p = 0.125$, so the effect does not meet our criterion of agreement between both tests. Hidden multi-issue workloads gained only 1.04$\times$. Visible hotspots showed no significant speed (0.98$\times$) or correctness improvement.

Overall, profiling improved speed only in the feedback-loop setting for hidden hotspots. Unlike independent sampling, the feedback loop provided updated profiles as the code improved. This allowed models to examine the remaining costs after earlier optimizations.

\subsection{Execution Feedback Improved Correctness, but Not Speed}
\label{sec:feedback}

Execution feedback increased correctness but did not improve speed (Figure~\ref{fig:effects}, bottom rows). At six calls, 82\% of feedback loops returned a correct rewrite without profiles, against 71\% for six independent samples. With profiles, the shares were 81\% and 70\% (Table~\ref{tab:outcomes}). This gain was significant in both sign-flip tests and in both profile conditions (Figure~\ref{fig:effects-correctness}). It stayed between 8 and 13 points when one model or workload was left out (Appendix~\ref{app:tests}). Loop results were not measurably faster than the best of six samples: 1.07$\times$ without profiles and 1.01$\times$ with profiles (Figure~\ref{fig:effects-speed}).

The gain differed by workload type (Table~\ref{tab:outcomes}). Without profiling, visible single-issue workloads showed a statistically significant correctness gain of 13.6 percentage points, rising from 82\% to 95\% ($p = 0.016$; Table~\ref{tab:profile-tests}). Multi-issue workloads showed comparable or larger point gains (15.7 points for visible, 66\% to 82\%, and 17.8 points for hidden, 42\% to 60\%), though these four-workload subgroups did not reach workload-level significance. Hidden single-issue workloads, where six independent samples were already often correct, showed no gain (82\% for six samples versus 78\% for loops).

\begin{figure*}[t]
    \centering
    \includegraphics[width=\textwidth]{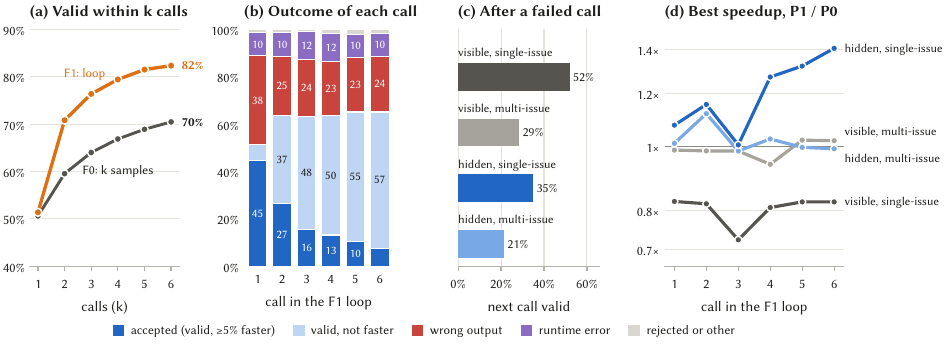}
    \Description{Four panels. (a) Lines for the share of attempts with a valid rewrite within k calls: the feedback loop rises from 51 to 82 percent over six calls, independent samples from 51 to 70 percent. (b) Stacked bars for the outcome of each of the six loop calls: accepted rewrites fall from 45 to 8 percent while valid rewrites that are not faster grow, and wrong outputs drop from 38 to about 24 percent. (c) Horizontal bars for how often the call after a failed call is valid: 52, 29, 35 and 21 percent for visible single-issue, visible multi-issue, hidden single-issue and hidden multi-issue workloads. (d) Lines for the best speedup with a profile over without one after each call: hidden single-issue workloads rise to 1.40 times by call 6, the other types stay near 1 times, and visible single-issue workloads stay near 0.8 times.}
    \caption{Progress over six feedback-loop calls. (a) Chance of at least one valid rewrite within $k$ calls, compared with independent sampling. (b) Validation and acceptance outcomes by call. (c) Chance of a valid rewrite on the call after a failure. (d) P1/P0 ratio of the best speedup so far, using timings collected during generation.}

    {%
        \phantomsubcaption\label{fig:loop-valid}\phantomsubcaption\label{fig:loop-outcomes}\phantomsubcaption\label{fig:loop-repair}\phantomsubcaption\label{fig:loop-speedup}}
    \label{fig:loop-lifetime}
\end{figure*}

The correctness advantage appeared as soon as models received feedback (Figure~\ref{fig:loop-valid}). At the first call, both independent sampling and feedback loops produced valid rewrites almost 50\% of the time. By the second call, 71\% of loops had produced at least one valid rewrite, compared with 60\% for two independent samples. Feedback helped models recover from earlier failures. The share of calls producing wrong outputs fell from 38\% at the first call to 23--25\% in later calls (Figure~\ref{fig:loop-outcomes}). However, the ability to repair failures depended on the workload. After an unsuccessful call, the next rewrite was valid 52\% of the time for visible single-issue workloads, but only 21\% for hidden multi-issue workloads (Figure~\ref{fig:loop-repair}; Table~\ref{tab:repair}).

Speed improvements were concentrated in the earlier calls. At the first call, 45\% of rewrites were accepted because they were at least 5\% faster than the current best. This share declined to 8\% by the sixth call (Figure~\ref{fig:loop-outcomes}). The benefit of profiling on hidden single-issue workloads developed later. Their speedup ratio between P1 and P0 remained at or below 1.16$\times$ during the first three calls, but reached 1.40$\times$ by the sixth (Figure~\ref{fig:loop-speedup}). Note that Figure~\ref{fig:loop-speedup} averages over all loops using generation-machine timings (assigning 1.0$\times$ when no rewrite is accepted), so a few unsolved P1 loops on high-speedup workloads such as \wl{fibonacci\_sum} pull the visible single-issue curve near 0.8$\times$, whereas the paired final-timing comparison over matched correct results shows no effect (0.98$\times$, Figure~\ref{fig:effects-speed}).

\begin{figure*}[t]
    \centering
    \includegraphics[width=0.78\textwidth]{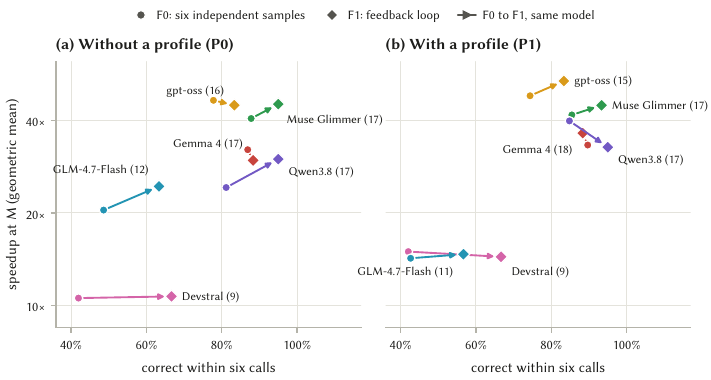}
    \Description{Two scatter panels, without (a) and with (b) a profile. Each of the six models has a circle for six independent samples and a diamond for the feedback loop, joined by an arrow. The horizontal axis is the chance of a correct result within six calls, from 40 to 100 percent, and the vertical axis the geometric mean speedup on a logarithmic scale, from 10 to 40 times. Most arrows point to the right with little vertical change: feedback raises correctness, most for Devstral and GLM-4.7-Flash, but not speed.}
    \caption{Model correctness and speed at six calls, (a) without and (b) with profiling. Arrows connect independent sampling (F0, circles) to feedback loops (F1, diamonds). Speedups use workloads with correct results in both conditions (counts in parentheses); vertical positions compare F0 and F1 within each model rather than across models with different workload counts.}

    {%
        \phantomsubcaption\label{fig:models-p0}\phantomsubcaption\label{fig:models-p1}}
    \label{fig:models}
\end{figure*}

Feedback also improved correctness across models, although the gains differed (Figure~\ref{fig:models}). Without profiling, correctness improved most for Devstral (25 percentage points), followed by GLM-4.7-Flash and Qwen3.8 (14 each), Muse Glimmer (7) and gpt-oss (5).
Gemma~4 showed little change, with correctness remaining between 87\% and 88\%. Models with lower initial correctness, particularly Devstral and GLM-4.7-Flash, showed the largest improvements, although their correctness rates remained below those of the other models.

These correctness improvements were not accompanied by similar speed gains (Figure~\ref{fig:models-p0}). For every model, the loop result achieved a speedup close to that of the best of six independent samples, with ratios ranging from approximately 0.9$\times$ to 1.2$\times$ (Table~\ref{tab:models-f0f1}). Some models became slightly faster with feedback, and others slightly slower. With profiles, the pattern was similar (Figure~\ref{fig:models-p1}). The effect of feedback also varied with profiling for the same model. For Qwen3.8, the loop achieved 1.2$\times$ the speedup of the best of six independent samples without profiling, but only 0.8$\times$ with profiling.

Thus, execution feedback helped models correct unsuccessful rewrites and increased their chances of producing correct code. However, it did not consistently improve the best speedup achieved within six calls.

\subsection{How Models Achieved Performance Improvements}
\label{sec:changes}

The fastest correct rewrites often made several changes to the original function. Table~\ref{tab:benchmarks} summarizes the main optimizations and their speedups for each workload. Appendix~\ref{app:workloads} shows the best-performing rewrite for each workload beside the original, highlighting its main change.

For visible single-issue workloads, the fastest rewrites generally replaced the original algorithm with a more efficient library function or a simpler algorithm. Examples include \texttt{np.sort} for sorting, \texttt{np.dot} for matrix multiplication, \texttt{str.find} for string search, a sieve for prime numbers and a single loop for Fibonacci calculations. Most correct rewrites made similar changes, so their median speedups were often close to the fastest one (Table~\ref{tab:benchmarks}). However, not all algorithmic replacements produced large gains. In \wl{sum\_of\_squares} and \wl{monte\_carlo\_pi}, moving calculations to NumPy improved speed by only about 2$\times$. The original loops performed little work per element, so the cost of converting lists into arrays provided limited benefit.

For hidden single-issue workloads, most correct rewrites identified the main performance problem even without profiling and replaced inefficient data structures or avoided repeated copying. For example, \wl{dedupe\_events} used a \texttt{set} instead of repeated list searches, \wl{stack\_frames} constructed an array in one operation, and \wl{build\_report} joined a list of strings instead of repeatedly appending to a growing string. These changes removed operations whose costs grew quadratically with input size, explaining why their speedups increased at L (Table~\ref{tab:outcomes}).

The fastest rewrites of hidden single-issue workloads sometimes went further by addressing costs that remained after the initial improvement. In \wl{rolling\_median}, the fastest rewrite came from a P1F1 loop (Table~\ref{tab:benchmarks}). Its first rewrite computed the medians with \texttt{np.median}, and the refreshed profile pointed to that call. The next rewrite replaced it with \texttt{np.partition} (Listing~\ref{lst:loop-example-rolling}, appendix). A similar pattern appeared in \wl{build\_report}, where the updated profile highlighted row formatting after repeated string copying had been removed (Listing~\ref{lst:loop-example}, appendix). These examples help explain why six of the eight fastest rewrites for hidden-hotspot workloads came from feedback loops with profiling (P1F1).

Multi-issue workloads required changes to several processing stages to achieve the largest speedups. In \wl{graph\_bfs\_paths}, typical correct rewrites replaced the queue with a \texttt{deque}, with a median speedup of about 1.4$\times$. The fastest rewrite additionally replaced string node names with integers and avoided constructing summary strings, reaching 3.5$\times$ (Table~\ref{tab:benchmarks}). Such changes were harder to make correctly because modifications to one stage had to preserve the inputs and behavior expected by subsequent stages. Several workloads illustrate these correctness challenges (Appendix~\ref{app:mismatch}). In \wl{inventory\_report}, the catalog lists some products twice with different prices. The original used the first price, but many rewrites built a dictionary that kept the last one, which changed the output. In \wl{data\_pipeline}, replacing the original sorting procedure with Python's stable sort changed the order of categories with equal counts. For \wl{parse\_log\_window}, models often failed when replacing \texttt{datetime.strptime} with faster parsing code because some timestamps lacked leading zeros. Feedback helped resolve this problem. The chance that six independent samples contained a correct rewrite was only 25\% without profiles and 17\% with profiles, while 83\% of loops returned one (Table~\ref{tab:results}, appendix). After receiving an error message, the loops produced a correct replacement that split and padded the timestamp fields. The fastest was about 14$\times$ faster, while the median correct rewrite was only about 1.2$\times$ faster (Table~\ref{tab:benchmarks}).

Feedback loops produced the fastest correct rewrite for 17 of the 20 workloads and improved the best speedup by at least 10\% for eight. Muse Glimmer and Gemma~4 generated 15 of the 20 fastest rewrites. Both models also had relatively high correctness rates (Figure~\ref{fig:models}). However, some rewrites made performance worse by changing the data representation without replacing the slow algorithm. Of the 43 harmful independent samples, 30 were rewrites of \wl{bubble\_sort} by Devstral and GLM-4.7-Flash. These rewrites retained the original sorting loops but operated on NumPy arrays, making repeated element access more expensive. This explains part of the lower speedups observed for these models in Figure~\ref{fig:models}.

\section{Discussion}
\label{sec:threats}

\subsection{Implications for Profile-Guided Optimization}

The benefit of profiling depends on both the generation protocol and the workload. Supplying the original profile did not significantly improve independent rewrites, even for hidden hotspots. In feedback loops, however, profiling improved speed by 1.20$\times$ on hidden-hotspot workloads, driven primarily by hidden single-issue workloads (1.33$\times$, an exploratory split over four workloads), with no comparable gain on visible hotspots or hidden multi-issue workloads. Models can often spot the primary optimization from source code alone, whereas refreshed profiles expose remaining bottlenecks after an initial fix, as in \wl{rolling\_median} and \wl{build\_report} (Listings~\ref{lst:loop-example-rolling} and~\ref{lst:loop-example}). Consistently, six of the eight fastest correct rewrites for hidden-hotspot workloads came from P1F1 loops at call~2 or later (Table~\ref{tab:benchmarks}). Profile-guided tools~\cite{hasan2025open} should therefore re-profile accepted rewrites iteratively rather than supplying only the original profile.

Execution feedback played a complementary role: at six calls, loops improved correctness by 11 percentage points without measurably increasing speed, mainly by helping models repair failed attempts. Repair was much harder on multi-issue workloads, especially hidden multi-issue ones, where changing one stage can violate downstream invariants. Profiles offer little help there because they show where time is spent rather than what behavior must be preserved, and loops can only fix errors exposed during validation. Tools should therefore pair iterative profiling with strict edge-case and Python-type checks rather than testing only on a typical input.

\subsection{Threats to Validity and Limitations}

Several threats qualify these findings.
\emph{Internal validity}: P1F1 refreshed the profile alongside error and timing feedback, so isolating profile refreshing alone requires an ablation loop that keeps the original profile static. In addition, the 12 visible-hotspot workloads are classic or previously studied tasks that models may have seen during pretraining, whereas the eight hidden-hotspot workloads are custom, so familiarity may explain part of the visibility contrast. Renamed copies of four classic workloads, with new identifiers and loop forms, test part of this (288 additional P0F0 samples). Their correct rewrites ran as fast as those of the originals (median run times within 5\%), and correctness was similar (69\% vs.\ 66\%) except for the renamed string search, whose rewrites often mishandled an empty pattern (15\% vs.\ 50\% correct). Renaming does not hide a familiar algorithm, however.

\emph{Construct and measurement validity}: our correctness rules were strict. Accepting NumPy scalars would raise independent-sample correctness from 50\% to at most 62\%; the static check falsely rejected 37 pure-function calls (e.g., \texttt{np.char.add}) and 10 \texttt{from \_\_future\_\_} imports; and held-out tests rejected 10 \wl{stack\_frames} rewrites whose altered summation order shifted near-zero residues past the $10^{-12}$ absolute tolerance. For timing, frequency scaling and turbo boost remained enabled on one x86 CPU, and 58 of 2,948 timings never passed the 3\% drift check (likely memory-layout or system jitter~\cite{mytkowicz2009wrong,curtsinger2013stabilizer}); excluding them changes no reported effect by more than 0.001.

\emph{Statistical and external validity}: the benchmark comprises 20 standalone Python functions, limiting power in four-workload subgroups, and model--workload pairs share workloads, which is why we require agreement between workload-level and pair-level sign-flip tests. Finally, we evaluated six 4-bit quantized 20--30B open-weight models with minimal or no reasoning; larger, full-precision, or reasoning-intensive models and whole programs may behave differently. Our framework separates profiling from feedback under equal budgets, staged validation and fresh-process timing, providing a controlled basis for extending these evaluations.

\section{Conclusion}
\label{sec:conclusion}

We studied when performance profiles help language models optimize Python code across 20 workloads and six open-weight models, separating profiling from execution feedback under equal model-call budgets. Providing the original profile did not measurably improve independent rewrites, whereas profiling within feedback loops improved speed by 1.20$\times$ on hidden-hotspot workloads. Execution feedback improved correctness by 11 percentage points without measurably increasing speed, and multi-issue workloads remained harder in both correctness and speedup. These findings highlight complementary roles for profiling and feedback. We release our benchmark, prompts, outputs, timings and analysis code\footnote{\url{https://anonymous.4open.science/r/llm-scalene-profiling-558F}} to support extensions to larger programs, stronger models and new optimization strategies.

\bibliographystyle{ACM-Reference-Format}
\bibliography{references}

\FloatBarrier
\appendix
\setcounter{table}{0}\setcounter{figure}{0}\setcounter{listing}{0}
\renewcommand{\thetable}{A\arabic{table}}
\renewcommand{\thefigure}{A\arabic{figure}}
\renewcommand{\thelisting}{A\arabic{listing}}
\renewcommand{\topfraction}{0.9}\renewcommand{\bottomfraction}{0.8}\renewcommand{\textfraction}{0.07}
\renewcommand{\floatpagefraction}{0.75}\setcounter{topnumber}{3}\setcounter{bottomnumber}{2}\setcounter{totalnumber}{4}
\onecolumn
\raggedbottom
\section{Profiling Details}
\label{app:profiling}

We profiled each original function with Scalene 1.5.55 on its M input (seed 42). The input was generated and the module loaded before profiling began. Every call ran to completion, so the profiled time could exceed three seconds.

Scalene reports three time categories for each line: Python, native and system. A line's share of the profiled time is the sum of its three categories divided by the same sum over all lines of the function. Scalene derives system time from CPU utilization, so this category does not by itself show which operation caused the time. Scalene also estimates the bytes copied on each line. We report this as a copy rate: the bytes copied divided by the duration of the profiled run. For example, the string append of \wl{build\_report} (Listing~\ref{lst:hotspot-build-report}, line~6) receives 15.8\% Python, 1.0\% native and 83.3\% system time, and copies 2,403~MB/s.

Each P1 prompt lists every line that takes at least 1\% of the profiled time, allocates at least 1~MB or copies at least 100~MB/s. If more than 20 lines qualify, the 20 with the largest time shares are kept, in source order. For each line, the report gives its number, its three time shares, the megabytes allocated, its copy rate and its source text. Listing~\ref{lst:loop-example} shows such reports.

The visibility and issue labels are judgments based on the source and its profile. Neither label uses a time-share threshold or a count of profiled lines. For example, \wl{inventory\_report} is multi-issue although catalog lookup takes 96\% of its profiled time, because its intermediate records, aggregation and formatting can each be changed separately. Appendix~\ref{app:workloads} gives the reasons for the labels of every workload.

\section{Inputs and Correctness Checks}
\label{app:input-validation}

\subsection{Inputs and Original Run Times}

Table~\ref{tab:inputs} lists the input generators and the fixed S, M and L sizes. To choose M, we timed the original in four fresh processes and moved the size towards one second when the run time fell outside 0.5--2 seconds. S and L were scaled with M. Table~\ref{tab:original-times} gives the original's median run time at M in the final timing, pooled over all its runs in the M blocks. For \wl{stack\_frames}, this median (2.95~s) exceeds the target, but we kept the fixed size.

\begin{table}[!htbp]
\centering
\small
\caption{Input generators and size parameters for the small (S), main (M) and large (L) inputs. Seeds are 42 for the main input, 7 for the S input among the edge cases and 1234 for the held-out inputs.}
\label{tab:inputs}
\resizebox{\textwidth}{!}{\begin{tabular}{lp{0.5\textwidth}rrr}
\toprule
Workload & Input of size $n$ & Small (S) & Main (M) & Large (L) \\
\midrule
\texttt{matrix\_multiply} & two $n\times n$ matrices of uniform floats & 100 & 250 & 400 \\
\texttt{bubble\_sort} & $n$ random integers in $[0, 10^5]$ & 2,000 & 6,000 & 12,000 \\
\texttt{repeated\_hashing} & $n$ rounds over a fixed 17-byte string & 300,000 & 2,000,000 & 8,000,000 \\
\texttt{matrix\_stats} & an $n\times n$ matrix of uniform floats & 800 & 1,800 & 3,600 \\
\texttt{prime\_sieve} & the limit $n$ & 100,000 & 600,000 & 2,000,000 \\
\texttt{graph\_bfs\_paths} & a path of $n$ nodes plus about $6n$ random edges; 50 sources & 4,000 & 12,000 & 30,000 \\
\texttt{fibonacci\_sum} & the count $n$ & 28 & 33 & 35 \\
\texttt{naive\_string\_search} & $n$ random lowercase letters; pattern \texttt{abcde} & 2,000,000 & 12,000,000 & 40,000,000 \\
\texttt{particle\_simulation} & $n$ points in a $100\times100$ square; threshold 5 & 1,000 & 2,200 & 4,400 \\
\texttt{sum\_of\_squares} & the integers $0,\dots,n-1$ & 1,000,000 & 10,000,000 & 40,000,000 \\
\texttt{monte\_carlo\_pi} & $n$ random points in the unit square & 2,000,000 & 12,000,000 & 40,000,000 \\
\texttt{data\_pipeline} & $n$ CSV lines over 200 categories & 200,000 & 1,000,000 & 4,000,000 \\
\texttt{stack\_frames} & $n$ frames of 32 floats & 4,000 & 12,000 & 24,000 \\
\texttt{dedupe\_events} & $n$ events from $n/4$ users over 22 kinds & 2,500 & 7,000 & 14,000 \\
\texttt{build\_report} & $n$ rows of name, quantity and price & 20,000 & 60,000 & 120,000 \\
\texttt{rolling\_median} & $n$ Gaussian values; window 301 & 20,000 & 80,000 & 300,000 \\
\texttt{sessionize} & $n$ clicks: 15 long bot sessions plus random users; gap 30 min & 50,000 & 200,000 & 400,000 \\
\texttt{feature\_transform} & $n$ uniform values in $[-20, 30]$; 12 bin edges & 1,000,000 & 4,000,000 & 12,000,000 \\
\texttt{parse\_log\_window} & $n$ log lines, two per second, five levels & 50,000 & 200,000 & 800,000 \\
\texttt{inventory\_report} & $n$ orders over 1,500 SKUs (2\% unknown); 1,520 catalog entries & 15,000 & 60,000 & 200,000 \\
\bottomrule
\end{tabular}
}
\end{table}

\begin{table}[!htbp]
\centering
\small
\caption{Run times of the original functions at M in the final timing. Each run is one call in a fresh process. \emph{Original runs} counts the runs pooled over all M blocks of the workload.}
\label{tab:original-times}
\begin{tabular}{lrrr}
\toprule
Workload & M parameter $n$ & Original runs & Median (s) \\
\midrule
\wl{sum\_of\_squares} & 10,000,000 & 79 & 0.66 \\
\wl{bubble\_sort} & 6,000 & 132 & 1.66 \\
\wl{matrix\_multiply} & 250 & 116 & 0.74 \\
\wl{prime\_sieve} & 600,000 & 147 & 1.23 \\
\wl{fibonacci\_sum} & 33 & 117 & 0.93 \\
\wl{naive\_string\_search} & 12,000,000 & 132 & 1.30 \\
\wl{monte\_carlo\_pi} & 12,000,000 & 67 & 1.01 \\
\wl{repeated\_hashing} & 2,000,000 & 94 & 0.82 \\
\wl{data\_pipeline} & 1,000,000 & 45 & 1.29 \\
\wl{matrix\_stats} & 1,800 & 179 & 0.94 \\
\wl{graph\_bfs\_paths} & 12,000 & 378 & 1.40 \\
\wl{particle\_simulation} & 2,200 & 141 & 1.26 \\
\wl{dedupe\_events} & 7,000 & 122 & 0.91 \\
\wl{rolling\_median} & 80,000 & 108 & 1.15 \\
\wl{stack\_frames} & 12,000 & 170 & 2.95 \\
\wl{build\_report} & 60,000 & 435 & 1.99 \\
\wl{inventory\_report} & 60,000 & 30 & 0.96 \\
\wl{sessionize} & 200,000 & 95 & 1.16 \\
\wl{feature\_transform} & 4,000,000 & 88 & 1.10 \\
\wl{parse\_log\_window} & 200,000 & 55 & 1.65 \\
\bottomrule
\end{tabular}

\end{table}

\subsection{Static Check and Comparison Rules}

The static check parses the source without running it. Imports must come from an allowed list of standard-library modules or NumPy. The check rejects threads and processes, file and network access, dynamic code execution and access to interpreter internals. To prevent results from being kept between calls, it also rejects \texttt{global} statements, writes to module-level objects, mutable default arguments and cache decorators. These rules were strict. The check wrongly rejected 37 uses of pure functions such as \texttt{np.char.add} and ten \texttt{from \_\_future\_\_} imports.

The original function supplies the expected output for every test input. Results are compared recursively. Every position must have the same Python type. Lists and tuples must keep their order, and dictionaries their keys, key order and values. Strings, bytes, integers and booleans must match exactly. Floats are compared with \texttt{math.isclose}, with a relative tolerance of $10^{-9}$ and an absolute tolerance of $10^{-12}$. NumPy scalars are not accepted in place of Python scalars. After each call, the input is compared with a fresh copy to detect changes to it. To detect results kept between calls, the function is then called on the S input, the first targeted case and the S input again, and each result is compared with the original's. Checks run in a separate process with a 16~GB memory limit and a 60-second limit per call (120 seconds for the held-out L input).

\subsection{Targeted Cases}
\label{app:targeted-cases}

Table~\ref{tab:targeted} lists the targeted cases among the edge cases and among the held-out tests, and the behavior each case checks. The generated S, M and L inputs are not listed.

{\small
\setlength{\LTcapwidth}{\textwidth}
\begin{longtable}{@{}>{\raggedright\arraybackslash}p{0.15\textwidth} >{\raggedright\arraybackslash}p{0.405\textwidth} >{\raggedright\arraybackslash}p{0.405\textwidth}@{}}
\caption{Targeted cases of each workload and the behavior each case checks.}
\label{tab:targeted}\\
\toprule
Workload & Edge cases & Held-out tests \\
\midrule
\endfirsthead
\toprule
Workload & Edge cases & Held-out tests \\
\midrule
\endhead
\bottomrule
\endfoot
\multicolumn{3}{@{}l}{\emph{Visible hotspot}} \\
\wl{sum\_of\_squares} & (1) Empty list: the initial value. (2) $[0]$: the smallest non-empty input. (3) $[-3,-1,2]$: negative values. (4) Three values near $\pm3\times10^{9}$: a sum beyond the 64-bit integer range. & (1) $[7]$: a non-zero singleton. (2) $-1{,}000$ to $999$: values of both signs. (3) Three copies of $4\times10^{9}$: large integers. \\
\wl{bubble\_sort} & (1) Empty list. (2) $[5]$: a singleton. (3) $[3,1,3,2,1]$: duplicates. (4) $[-5,3,-1,0]$: signed values. (5) $[1,2,3,4,5]$: sorted input. & (1) 50 down to 1: reversed input. (2) $[0,0,0]$: equal values. (3) $[2,1]$: the smallest inversion. (4) 200 equal values: a longer constant list. \\
\wl{matrix\_multiply} & (1) $[[2.0]]\times[[3.0]]$: a $1\times1$ product and its nesting. (2) Signed $2\times2$ matrices: indexing and signs. (3) Random $25\times25$ matrices: longer sums. & (1) $[[0.0]]\times[[5.0]]$: a zero product. (2) $3\times3$ identity times a signed matrix: orientation. (3) Random $10\times10$ matrices: new values and sizes. \\
\wl{prime\_sieve} & Limits (1) 0 and (2) 1: empty ranges. (3) 2: the limit is excluded. (4) 3: the first prime. (5) 10 and (6) 1,000: short and longer ranges. & Limits (1) 4 and (2) 5: small limits. (3) 97: a prime limit is excluded. (4) 5,000: a longer range. \\
\wl{fibonacci\_sum} & (1) $n=0$, (2) 1 and (3) 2: the empty sum and the first terms. (4) $n=10$ and (5) 25: longer sums. & (1) $n=3$, (2) 5, (3) 20 and (4) 27: the same term count on new values. \\
\wl{naive\_string\_search} & (1) \texttt{aa} in \texttt{aaaaaa}: overlapping matches. (2) \texttt{abcd} in \texttt{abc}: a pattern longer than the text. (3) Empty pattern in \texttt{abc}: the original's \texttt{len(text)+1} rule. (4) \texttt{aba} in 20,000 random \texttt{a}/\texttt{b} characters: many overlaps. & (1) \texttt{a} in empty text: no match. (2) Empty pattern in empty text. (3) \texttt{abab} in \texttt{ababab}: longer overlaps. (4) \texttt{abca} in 5,000 random \texttt{a}/\texttt{b}/\texttt{c} characters: another alphabet. \\
\wl{monte\_carlo\_pi} & (1) $(0.6,0.8)$ and $(1.0,0.0)$: points on the circle. (2) $(0.5,0.5)$: an inside point and the return type. & (1) $(1.0,0.0)$ alone: a boundary point. (2) $(0.0,0.0)$: the origin. (3) 2,000 copies of one point: a longer input. \\
\wl{repeated\_hashing} & (1) \texttt{b"abc"}, 0 rounds: no hashing. (2) Empty bytes, 1 round. (3) \texttt{b"x"}, 1 round. (4) \texttt{b"scalene"}, 100 rounds: repeated hashing. & (1) 64 zero bytes, 3 rounds: binary input. (2) \texttt{b"abc"}, 1,000 rounds: a longer chain. \\
\wl{data\_pipeline} & (1) No records. (2) One record: a group of one. (3) Three categories with equal counts: the tie order of the original sort. (4) \texttt{cat a}, \texttt{CAT A} and \texttt{cat b}: cleaning and merging category names. & (1) Counts 3, 3, 1 and 1: two groups of ties. (2) $-2.5$ and $2.5$ in one category: signed statistics. (3) \texttt{x y z} and \texttt{XYZ}: merging another name. \\
\wl{matrix\_stats} & (1) $1\times1$ matrix. (2) $2\times2$ with a zero first row: a zero row sum. (3) $2\times2$ with a zero first column: a zero column mean. (4) $3\times5$ Gaussian matrix: a rectangular shape and signs. & (1) All-zero $2\times3$ matrix: both zero cases together. (2) $1\times4$ matrix: a single row. (3) $4\times1$ matrix with a zero: a single column. \\
\wl{graph\_bfs\_paths} & (1) No edges: an empty graph. (2) Edge $(1,2)$, sources 0 and 1: an absent source. (3) Two disconnected edges: separate searches. (4) Edge $(0,1)$, source 5: all sources absent. (5) 12-edge path, sources at both ends: distances and summaries. & (1) A self-loop at node 3 and edge $(3,4)$: revisiting a node. (2) Duplicate edges: no repeated visits. (3) 25-edge path with three sources in different orders. \\
\wl{particle\_simulation} & (1) No points. (2) One point: no pairs. (3) Two equal points and one exactly 5 away, threshold 5: zero distance and exclusion at the threshold. & (1) Three points 5 apart on a line, threshold 5: exclusion for several pairs. (2) Points 0.5 apart, threshold 1: an included pair. (3) Equal points, threshold 0: equality does not pass the threshold. \\
\multicolumn{3}{@{}l}{\emph{Hidden hotspot}} \\
\wl{dedupe\_events} & (1) No events. (2) One \texttt{Ping} event: an unsupported kind. (3) Repeated \texttt{Login} events, then \texttt{Logout}: duplicates, canonical names and first-seen order. (4) 300 events from 5 users: frequent duplicates. & (1) Only \texttt{Noop} and \texttt{Ping}: every event is removed. (2) Mixed \texttt{Share} and \texttt{Like} events: other kinds. (3) 1,000 events from 3 users: heavier repetition. \\
\wl{rolling\_median} & 200 values with windows (1) 1, (2) 2, (3) 200 and (4) 500: single, even, full-length and missing windows. (5) $[1,1,2,2,1]$, window 4: ties and smoothing at the ends. & (1) 50 values, window 3: odd windows. (2) One value, window 1. (3) Nine equal values, window 5: ties. (4) 40 values, window 6: even windows. \\
\wl{stack\_frames} & (1) No frames: the empty return. (2) One frame: zero spread in every column. (3) Three frames with one constant column: zero spread beside normal scaling. & (1) Two signed frames: negative values. (2) 50 frames with identical columns: a taller input. (3) Two all-zero frames: zero data. \\
\wl{build\_report} & (1) No rows: the header and empty totals. (2) A name longer than 12 characters, quantity 1,234,567, price 0.005: minimum field widths and rounding. (3) Prices 0.125 and 2.675: decimal rounding and totals. & (1) Zero quantity and price. (2) A negative quantity, prices 1.005 and 0.335: signed totals and rounding. (3) Ten random rows. \\
\wl{inventory\_report} & (1) No orders or catalog: the empty report with twelve months. (2) Orders for A and unknown Z, two prices for A: the first price and missing products. (3) Orders for unknown Q and known A: missing products add zero. & (1) Three catalog entries for B: the first price and catalog order. (2) 25 orders for A: monthly positions and sums. (3) No orders: unsold products are left out. \\
\wl{sessionize} & (1) No clicks. (2) Two users, equal times, a long gap and an \texttt{about} page: sorting, splitting and filtering. (3) A session with only \texttt{about}: the default \texttt{home}. (4) One \texttt{cart} and one \texttt{home} click: the tie order of page types. & (1) Gap 0: a split whenever time increases. (2) Clicks at 0, 5,000 and 5,001, gap 1,800: a split, then one session. (3) Unsorted clicks of two users with \texttt{about}. \\
\wl{feature\_transform} & (1) No values: the two-element empty return. (2) Negative, zero, small and large values: the three cases and the bins. (3) 0, 1, $-0.0$ and 0.9999999999: case boundaries and bin edges. & (1) Three values, two edges: one bin. (2) Two values, one edge: no bins. (3) $\pm10^{6}$ and 0.25: large values and a value exactly on an edge. \\
\wl{parse\_log\_window} & (1) No lines. (2) Unpadded and padded times in one minute, then a warning: time formats, grouping and counts. (3) One warning in each of 60 minutes: the tie order and the 50-result limit. & (1) Unpadded and padded times with \texttt{FATAL}: another level. (2) Lines across a month boundary: minute order and \texttt{INFO} left out. (3) 64 hourly errors over eight days: order and the limit across days. \\
\end{longtable}
}

\subsection{Rewrites Rejected by the Held-Out Tests}
\label{app:heldout}

The held-out tests rejected 12 of the 1,620 distinct valid rewrites. One rewrite of \wl{prime\_sieve} and one of \wl{parse\_log\_window} contained errors (Listings~\ref{lst:heldout-prime} and~\ref{lst:heldout-log}). The other ten were rewrites of \wl{stack\_frames} that compute the same values in a different order.

The original \wl{prime\_sieve} returns all primes below $n$. The rejected rewrite (Gemma~4, P1F1, call~3) sieves the odd numbers up to and including $n$ (Listing~\ref{lst:heldout-prime}b, line~7). When $n$ is odd and is a prime or the square of a prime, $n$ therefore enters the result. For example, the rewrite returns $[2,3,5]$ for $n=5$, where the original returns $[2,3]$. All generated limits are even, and the only odd limits among the edge cases, 1 and 3, are handled separately (lines~3 and~5). The held-out limits 5 and 97 exposed the error.

\begin{listing}[!htbp]
\begin{minipage}[t]{0.40\textwidth}
\textbf{(a) Original}
\begin{lstlisting}[style=code]
import math
def prime_sieve(n: int) -> list[int]:
    primes = []
    for candidate in range(2, n):
        is_prime = True
        for divisor in range(2, int(math.sqrt(candidate)) + 1):
            if candidate % divisor == 0:
                is_prime = False
                break
        if is_prime:
            primes.append(candidate)
    return primes
\end{lstlisting}
\end{minipage}\hfill
\begin{minipage}[t]{0.57\textwidth}
\textbf{(b) Rewrite rejected by the held-out tests}
\begin{lstlisting}[style=code]
import numpy as np
def prime_sieve(n: int) -> list[int]:
    if n <= 2:
        return []
    if n == 3:
        return [2]
    num_odds = (n - 1) // 2 + 1
    is_prime_odd = np.ones(num_odds, dtype=bool)
    is_prime_odd[0] = False
    limit = int((n - 1)**0.5)
    for i in range(1, (limit - 1) // 2 + 1):
        if is_prime_odd[i]:
            p = 2 * i + 1
            start = (p * p - 1) // 2
            is_prime_odd[start::p] = False
    primes_odd = 2 * np.nonzero(is_prime_odd)[0] + 1
    res = np.empty(len(primes_odd) + 1, dtype=int)
    res[0] = 2
    res[1:] = primes_odd
    return res.tolist()
\end{lstlisting}
\end{minipage}

\caption{\wl{prime\_sieve}: (a) the original and (b) the rewrite rejected by the held-out tests. The array at line~7 of (b) covers the odd numbers up to and including $n$.}
\label{lst:heldout-prime}
\end{listing}

The rejected \wl{parse\_log\_window} rewrite (gpt-oss, P1F0) counts minutes in Unix time (Listing~\ref{lst:heldout-log}b). It converts each timestamp with \texttt{dt.timestamp()}, which assumes local time (line~12), and converts back with \texttt{datetime.utcfromtimestamp}, which assumes UTC (line~21). The two cancel only when the local time zone is UTC. The generation machine ran in UTC, so the rewrite passed there. The held-out tests ran on a machine whose local time zone was not UTC, so every minute key moved by that zone's offset.

\begin{listing}[!htbp]
\begin{minipage}[t]{0.40\textwidth}
\textbf{(a) Original}
\begin{lstlisting}[style=code]
def parse_log_window(lines: list[str]) -> list[tuple[str, str, int]]:
    from datetime import datetime
    levels = ["DEBUG", "INFO", "WARN", "ERROR", "FATAL"]
    entries = []
    for line in lines:
        stamp, level, _ = line.split(" | ", 2)
        moment = datetime.strptime(stamp, "%Y-%m-%d %H:%M:%S")
        entries.append((moment.replace(second=0), level))
    counts = {}
    for minute, level in entries:
        key = minute.strftime("%Y-%m-%d %H:%M")
        if key not in counts:
            counts[key] = {lv: 0 for lv in levels}
        counts[key][level] += 1
    flagged = []
    for key in sorted(counts):
        for lv in levels[2:]:
            if counts[key][lv] > 0:
                flagged.append((key, lv, counts[key][lv]))
    flagged.sort(key=lambda r: (-r[2], r[0], r[1]))
    return flagged[:50]
\end{lstlisting}
\end{minipage}\hfill
\begin{minipage}[t]{0.57\textwidth}
\textbf{(b) Rewrite rejected by the held-out tests}
\begin{lstlisting}[style=code]
from collections import defaultdict
from datetime import datetime
from heapq import nlargest
from typing import List, Tuple
def parse_log_window(lines: List[str]) -> List[Tuple[str, str, int]]:
    levels = ["DEBUG", "INFO", "WARN", "ERROR", "FATAL"]
    dt_format = "%Y-%m-%d %H:%M:%S"
    entries: List[Tuple[int, str]] = []
    for line in lines:
        stamp, level, _ = line.split(" | ", 2)
        dt = datetime.strptime(stamp, dt_format)
        epoch_minute = int(dt.timestamp() // 60) * 60
        entries.append((epoch_minute, level))
    counts: defaultdict[int, dict[str, int]] = defaultdict(
        lambda: {lv: 0 for lv in levels}
    )
    for minute, level in entries:
        counts[minute][level] += 1
    flagged: List[Tuple[str, str, int]] = []
    for minute, level_counts in counts.items():
        ts = datetime.utcfromtimestamp(minute)
        key = ts.strftime("%Y-%m-%d %H:%M")
        for lv in levels[2:]:
            cnt = level_counts[lv]
            if cnt:
                flagged.append((key, lv, cnt))
    return nlargest(
        50,
        flagged,
        key=lambda r: (r[2], -int(datetime.strptime(r[0], "%Y-%m-%d %H:%M").timestamp()), r[1]),
    )
\end{lstlisting}
\end{minipage}

\caption{\wl{parse\_log\_window}: (a) the original and (b) the rewrite rejected by the held-out tests. Line~12 of (b) converts with the local time zone and line~21 back with UTC.}
\label{lst:heldout-log}
\end{listing}

The original \wl{stack\_frames} centers each column, divides it by its largest absolute deviation and then sums it: \texttt{(centered / spread).sum(axis=0)}. In exact arithmetic, every result is zero, so the original returns a rounding residue of up to about $2\times10^{-10}$. The ten rejected rewrites, from Gemma~4 and gpt-oss, divide once after summing: \texttt{centered.sum(axis=0) / spread}. This leaves a different residue. For values this close to zero, only the absolute tolerance of $10^{-12}$ applies. The largest difference from the original was $1.1\times10^{-13}$ at S and $4.1\times10^{-13}$ at M, but $1.0\times10^{-12}$ at L, which exceeded the tolerance. These rewrites are correct in exact arithmetic. We kept the strict rule for every workload, so they count as incorrect.

\subsection{Rewrites That Found the Cost but Changed the Output}
\label{app:mismatch}

Listings~\ref{lst:mismatch-inventory}--\ref{lst:mismatch-log} show one failed rewrite for each of the three workloads discussed in Section~\ref{sec:changes}. Each listing runs the original and the rewrite on a small input that exposes the difference.

\begin{listing}[!htbp]
\begin{minipage}[t]{0.48\textwidth}
\textbf{(a) Original}
\begin{lstlisting}[style=code,basicstyle=\scriptsize\ttfamily]
def inventory_report(orders: list[tuple[str, int]], catalog: list[tuple[str, float]]) -> str:
    revenue = []
    for sku, qty in orders:
        price = next((p for s, p in catalog if s == sku), 0.0)
        revenue.append((sku, qty * price))
    monthly = [0.0] * 12
    for month in range(12):
        for k in range(month, len(revenue), 12):
            monthly[month] += revenue[k][1]
    totals = {}
    for sku, amount in revenue:
        totals[sku] = totals.get(sku, 0.0) + amount
    lines = []
    for sku, _ in catalog:
        if sku in totals:
            lines.append(f"{sku}:{totals[sku]:.2f}")
    lines.append("monthly:" + ",".join(f"{m:.2f}" for m in monthly))
    return "\n".join(lines)
\end{lstlisting}
\textbf{Output}
\begin{lstlisting}[style=profile]
A:2.00
B:6.00
A:2.00
monthly:2.00,6.00,0.00,0.00,0.00,0.00,0.00,0.00,0.00,0.00,0.00,0.00
\end{lstlisting}
\end{minipage}\hfill
\begin{minipage}[t]{0.48\textwidth}
\textbf{(b) Rewrite with a wrong output}
\begin{lstlisting}[style=code,basicstyle=\scriptsize\ttfamily]
def inventory_report(orders: list[tuple[str, int]], catalog: list[tuple[str, float]]) -> str:
    price_map = {sku: price for sku, price in catalog}

    totals = {}
    monthly = [0.0] * 12

    for idx, (sku, qty) in enumerate(orders):
        price = price_map.get(sku, 0.0)
        amount = qty * price
        totals[sku] = totals.get(sku, 0.0) + amount
        monthly[idx % 12] += amount

    lines = [
        f"{sku}:{totals[sku]:.2f}"
        for sku, _ in catalog
        if sku in totals
    ]
    lines.append("monthly:" + ",".join(f"{m:.2f}" for m in monthly))

    return "\n".join(lines)
\end{lstlisting}
\textbf{Output}
\begin{lstlisting}[style=profile]
A:5.00
B:6.00
A:5.00
monthly:5.00,6.00,0.00,0.00,0.00,0.00,0.00,0.00,0.00,0.00,0.00,0.00
\end{lstlisting}
\end{minipage}
\par\smallskip
\begin{lstlisting}[style=profile]
Input: [('A', 1), ('B', 2)], [('A', 2.0), ('B', 3.0), ('A', 5.0)]
\end{lstlisting}

\caption{\wl{inventory\_report}: the original and a rewrite with a wrong output (gpt-oss, P1F0). Product A appears twice in the catalog, with prices 2.0 and 5.0. The original uses the first matching entry, so A costs 2.0. The rewrite builds a dictionary from the catalog (line~2 of (b)), where the later entry overwrites the earlier one, so A costs 5.0.}
\label{lst:mismatch-inventory}
\end{listing}

\begin{listing}[!htbp]
\begin{minipage}[t]{0.48\textwidth}
\textbf{(a) Original}
\begin{lstlisting}[style=code,basicstyle=\scriptsize\ttfamily]
def data_pipeline(raw_lines: list[str]) -> str:
    records = []
    for line in raw_lines:
        parts = line.split(",")
        id_ = int(parts[0])
        value = float(parts[1])
        raw_cat = parts[2]
        cat = ""
        for ch in raw_cat:
            if ch != " ":
                cat += ch.upper()
        records.append((id_, value, cat))

    groups = {}
    for id_, value, cat in records:
        if cat not in groups:
            groups[cat] = {"count": 0, "total": 0.0, "sum_sq": 0.0,
                           "min": value, "max": value}
        g = groups[cat]
        g["count"] += 1
        g["total"] += value
        g["sum_sq"] += value * value
        if value < g["min"]:
            g["min"] = value
        if value > g["max"]:
            g["max"] = value

    stats = []
    for cat in groups:
        g = groups[cat]
        avg = g["total"] / g["count"]
        variance = g["sum_sq"] / g["count"] - avg * avg
        std = variance ** 0.5 if variance > 0 else 0.0
        stats.append((cat, g["count"], avg, std, g["min"], g["max"]))

    for i in range(len(stats)):
        max_idx = i
        for j in range(i + 1, len(stats)):
            if stats[j][1] > stats[max_idx][1]:
                max_idx = j
        stats[i], stats[max_idx] = stats[max_idx], stats[i]

    report = ""
    for cat, count, avg, std, mn, mx in stats:
        report += f"{cat}: n={count}, avg={avg:.4f}, std={std:.4f}, range=[{mn:.4f},{mx:.4f}]\n"

    return report.strip()
\end{lstlisting}
\textbf{Output}
\begin{lstlisting}[style=profile]
C: n=2, avg=3.5000, std=0.5000, range=[3.0000,4.0000]
B: n=1, avg=2.0000, std=0.0000, range=[2.0000,2.0000]
A: n=1, avg=1.0000, std=0.0000, range=[1.0000,1.0000]
\end{lstlisting}
\end{minipage}\hfill
\begin{minipage}[t]{0.48\textwidth}
\textbf{(b) Rewrite with a wrong output}
\begin{lstlisting}[style=code,basicstyle=\scriptsize\ttfamily]
def data_pipeline(raw_lines: list[str]) -> str:
    groups = {}
    for line in raw_lines:
        parts = line.split(",")
        id_ = int(parts[0])
        value = float(parts[1])
        cat = parts[2].replace(" ", "").upper()

        if cat not in groups:
            groups[cat] = [0, 0.0, 0.0, value, value]
        g = groups[cat]
        g[0] += 1
        g[1] += value
        g[2] += value * value
        if value < g[3]:
            g[3] = value
        elif value > g[4]:
            g[4] = value

    stats = []
    for cat, g in groups.items():
        count = g[0]
        total = g[1]
        sum_sq = g[2]
        mn = g[3]
        mx = g[4]
        avg = total / count
        variance = sum_sq / count - avg * avg
        std = variance ** 0.5 if variance > 0 else 0.0
        stats.append((cat, count, avg, std, mn, mx))

    stats.sort(key=lambda x: x[1], reverse=True)

    report_parts = []
    for cat, count, avg, std, mn, mx in stats:
        report_parts.append(f"{cat}: n={count}, avg={avg:.4f}, std={std:.4f}, range=[{mn:.4f},{mx:.4f}]")

    return "\n".join(report_parts)
\end{lstlisting}
\textbf{Output}
\begin{lstlisting}[style=profile]
C: n=2, avg=3.5000, std=0.5000, range=[3.0000,4.0000]
A: n=1, avg=1.0000, std=0.0000, range=[1.0000,1.0000]
B: n=1, avg=2.0000, std=0.0000, range=[2.0000,2.0000]
\end{lstlisting}
\end{minipage}
\par\smallskip
\begin{lstlisting}[style=profile]
Input: ['1,1.0,a', '2,2.0,b', '3,3.0,c', '4,4.0,c']
\end{lstlisting}

\caption{\wl{data\_pipeline}: the original and a rewrite with a wrong output (Qwen3.8, P1F0). Categories A and B both have one record. The original orders categories with a selection sort (lines~36--41 of (a)), which swaps elements and puts B before A. The rewrite uses Python's \texttt{sort} (line~32 of (b)), which keeps tied categories in their first-seen order, A before B.}
\label{lst:mismatch-pipeline}
\end{listing}

\begin{listing}[!htbp]
\begin{minipage}[t]{0.32\textwidth}
\textbf{(a) Original}
\begin{lstlisting}[style=code,basicstyle=\scriptsize\ttfamily]
def parse_log_window(lines: list[str]) -> list[tuple[str, str, int]]:
    from datetime import datetime
    levels = ["DEBUG", "INFO", "WARN", "ERROR", "FATAL"]
    entries = []
    for line in lines:
        stamp, level, _ = line.split(" | ", 2)
        moment = datetime.strptime(stamp, "%Y-%m-%d %H:%M:%S")
        entries.append((moment.replace(second=0), level))
    counts = {}
    for minute, level in entries:
        key = minute.strftime("%Y-%m-%d %H:%M")
        if key not in counts:
            counts[key] = {lv: 0 for lv in levels}
        counts[key][level] += 1
    flagged = []
    for key in sorted(counts):
        for lv in levels[2:]:
            if counts[key][lv] > 0:
                flagged.append((key, lv, counts[key][lv]))
    flagged.sort(key=lambda r: (-r[2], r[0], r[1]))
    return flagged[:50]
\end{lstlisting}
\textbf{Output}
\begin{lstlisting}[style=profile]
('2026-03-04 08:05', 'ERROR', 2)
('2026-03-04 08:06', 'WARN', 1)
\end{lstlisting}
\end{minipage}\hfill
\begin{minipage}[t]{0.32\textwidth}
\textbf{(b) Call 1: wrong output}
\begin{lstlisting}[style=code,basicstyle=\scriptsize\ttfamily]
from datetime import datetime
from collections import defaultdict

def parse_log_window(lines: list[str]) -> list[tuple[str, str, int]]:
    counts = defaultdict(lambda: {"DEBUG": 0, "INFO": 0, "WARN": 0, "ERROR": 0, "FATAL": 0})

    for line in lines:
        parts = line.split(" | ", 2)
        if len(parts) < 2:
            continue

        stamp = parts[0]
        level = parts[1]

        minute_key = stamp[:16]

        counts[minute_key][level] += 1

    flagged = []
    target_levels = ("WARN", "ERROR", "FATAL")

    sorted_keys = sorted(counts.keys())

    for key in sorted_keys:
        lvl_counts = counts[key]
        for lv in target_levels:
            count = lvl_counts[lv]
            if count > 0:
                flagged.append((key, lv, count))

    flagged.sort(key=lambda r: (-r[2], r[0], r[1]))

    return flagged[:50]
\end{lstlisting}
\textbf{Output}
\begin{lstlisting}[style=profile]
('2026-03-04 08:05', 'ERROR', 1)
('2026-03-04 08:06', 'WARN', 1)
('2026-3-4 8:5:2', 'ERROR', 1)
\end{lstlisting}
\end{minipage}\hfill
\begin{minipage}[t]{0.32\textwidth}
\textbf{(c) Call 4: corrected}
\begin{lstlisting}[style=code,basicstyle=\scriptsize\ttfamily]
from datetime import datetime
from collections import defaultdict

def parse_log_window(lines: list[str]) -> list[tuple[str, str, int]]:
    counts = defaultdict(int)

    target_levels = {"WARN", "ERROR", "FATAL"}

    for line in lines:
        try:
            parts = line.split(" | ", 2)
            if len(parts) < 2:
                continue

            stamp_str = parts[0]
            level = parts[1]

            if level not in target_levels:
                continue

            date_part, time_part = stamp_str.split(" ")

            date_subparts = date_part.split("-")
            year = date_subparts[0]
            month = date_subparts[1].zfill(2)
            day = date_subparts[2].zfill(2)

            time_subparts = time_part.split(":")
            hour = time_subparts[0].zfill(2)
            minute = time_subparts[1].zfill(2)

            minute_key = f"{year}-{month}-{day} {hour}:{minute}"

            counts[(minute_key, level)] += 1

        except (ValueError, IndexError):
            continue

    flagged = []
    for (minute, level), count in counts.items():
        flagged.append((minute, level, count))

    flagged.sort(key=lambda r: (-r[2], r[0], r[1]))

    return flagged[:50]
\end{lstlisting}
\textbf{Output}
\begin{lstlisting}[style=profile]
('2026-03-04 08:05', 'ERROR', 2)
('2026-03-04 08:06', 'WARN', 1)
\end{lstlisting}
\end{minipage}
\par\smallskip
\begin{lstlisting}[style=profile]
Input: ['2026-3-4 8:5:2 | ERROR | x', '2026-03-04 08:05:59 | ERROR | y', '2026-03-04 08:06:00 | WARN | z']
\end{lstlisting}

\caption{\wl{parse\_log\_window}: two calls of one P1F1 loop (Gemma~4). The first input line has an unpadded timestamp, which \texttt{datetime.strptime} accepts. (b) The first call takes the first 16 characters of the timestamp (line~15), so the unpadded line forms its own minute and the count for 08:05 drops to 1. (c) After the error message, the fourth call splits the date and time fields and pads each with \texttt{zfill} (lines~21--30), which restores the original output. This loop result was the fastest correct rewrite of the workload (14.3$\times$).}
\label{lst:mismatch-log}
\end{listing}

\FloatBarrier
\section{Workloads}
\label{app:workloads}

This appendix describes each workload, the reasons for its labels and its typical correct rewrites. Each listing shows the original function in (a) and its fastest correct rewrite from Table~\ref{tab:benchmarks} in (b). The title of (b) gives the condition, the model, the loop call for F1 and the speedup at M. Highlighted lines carry the main change. Comments and docstrings are removed. Profile shares refer to M. Counts refer to the 144 independent samples of each workload (12 samples, six models and two profile conditions), and counts of rewrite patterns may overlap. Median speedups are over the correct independent samples.

\subsection{Visible-Hotspot Workloads}
\label{ap_subsec:workloads_hotspots}

\subsubsection{\wl{sum\_of\_squares}}

The function sums the squares of a list of integers. The line \texttt{total += x * x} takes all profiled time (Listing~\ref{lst:src-sum-of-squares}a, line~4). The hotspot is visible because the loop repeats this work for every value. The workload is single-issue because squaring and summing form one task. All 67 correct independent samples compute a NumPy dot product (median 1.90$\times$). Among the failed samples, 47 overflowed the NumPy \texttt{int64} type on large values and 27 returned a NumPy type.

\begin{listing}[!htbp]
\begin{minipage}[t]{0.47\textwidth}
\textbf{(a) Original}
\begin{lstlisting}[style=code,basicstyle=\tiny\ttfamily]
def sum_of_squares(numbers: list[int]) -> float:
    total = 0.0
    for x in numbers:
        total += x * x
    return total
\end{lstlisting}
\end{minipage}\hfill
\begin{minipage}[t]{0.51\textwidth}
\textbf{(b) Fastest correct rewrite: P1F1, Gemma 4, call 6 of 6, 2.3$\times$}
\begin{lstlisting}[style=best,basicstyle=\tiny\ttfamily]
import numpy as np

def sum_of_squares(numbers: list[int]) -> float:
    if not numbers:
        return 0.0

@<    arr = np.fromiter(numbers, dtype=np.float64)>@

@<    return float(np.dot(arr, arr))>@
\end{lstlisting}
\end{minipage}

\caption{\wl{sum\_of\_squares}: the rewrite converts the list with \texttt{np.fromiter} and replaces the Python loop with a NumPy dot product.}
\label{lst:src-sum-of-squares}
\end{listing}

\subsubsection{\wl{bubble\_sort}}

The function sorts a list of random integers with nested loops. Swaps take 69\% and comparisons 31\% of the profiled time (Listing~\ref{lst:src-bubble-sort}a, lines~6--7). The hotspot is visible because the loops show the comparisons and swaps directly. The workload is single-issue because both belong to one sorting algorithm. Of 128 correct independent samples, 94 call \texttt{sorted} (median 3,517$\times$). Some GLM-4.7-Flash and Devstral rewrites kept the loops but moved the data into a NumPy array, where indexing single elements is slower. These rewrites were as slow as 0.11$\times$.

\begin{listing}[!htbp]
\begin{minipage}[t]{0.47\textwidth}
\textbf{(a) Original}
\begin{lstlisting}[style=code,basicstyle=\tiny\ttfamily]
def bubble_sort(arr: list[int]) -> list[int]:
    arr = arr[:]
    length = len(arr)
    for i in range(length):
        for j in range(0, length - i - 1):
            if arr[j] > arr[j + 1]:
                arr[j], arr[j + 1] = arr[j + 1], arr[j]
    return arr
\end{lstlisting}
\end{minipage}\hfill
\begin{minipage}[t]{0.51\textwidth}
\textbf{(b) Fastest correct rewrite: P0F1, GLM-4.7-Flash, call 6 of 6, 4{,}570$\times$}
\begin{lstlisting}[style=best,basicstyle=\tiny\ttfamily]
import numpy as np

def bubble_sort(arr: list[int]) -> list[int]:
@<    sorted_arr = np.sort(np.array(arr, dtype=np.int32))>@
    return sorted_arr.tolist()
\end{lstlisting}
\end{minipage}

\caption{\wl{bubble\_sort}: \texttt{np.sort} replaces the nested sorting loops.}
\label{lst:src-bubble-sort}
\end{listing}

\subsubsection{\wl{matrix\_multiply}}

The function multiplies two square matrices with a triple loop. The innermost multiplication and addition take 99\% of the profiled time (Listing~\ref{lst:src-matrix-multiply}a, lines~4--8). The hotspot is visible because the loops show every multiplication. The workload is single-issue because all work belongs to one matrix product. All 134 correct independent samples use NumPy matrix multiplication (median 139$\times$). Nine of the ten failed samples raised a \texttt{ValueError}, because NumPy~2 does not build an array from a list without copying it.

\begin{listing}[!htbp]
\begin{minipage}[t]{0.47\textwidth}
\textbf{(a) Original}
\begin{lstlisting}[style=code,basicstyle=\tiny\ttfamily]
def matrix_multiply(A: list[list[float]], B: list[list[float]]) -> list[list[float]]:
    size = len(A)
    C = [[0.0] * size for _ in range(size)]
    for i in range(size):
        for j in range(size):
            s = 0.0
            for k in range(size):
                s += A[i][k] * B[k][j]
            C[i][j] = s
    return C
\end{lstlisting}
\end{minipage}\hfill
\begin{minipage}[t]{0.51\textwidth}
\textbf{(b) Fastest correct rewrite: P0F1, GLM-4.7-Flash, call 5 of 6, 141$\times$}
\begin{lstlisting}[style=best,basicstyle=\tiny\ttfamily]
import numpy as np

def matrix_multiply(A: list[list[float]], B: list[list[float]]) -> list[list[float]]:
    a = np.asarray(A, dtype=float)
    b = np.asarray(B, dtype=float)

@<    c = np.dot(a, b)>@

    return c.tolist()
\end{lstlisting}
\end{minipage}

\caption{\wl{matrix\_multiply}: \texttt{np.dot} replaces the triple loop.}
\label{lst:src-matrix-multiply}
\end{listing}

\subsubsection{\wl{prime\_sieve}}

Despite its name, the function finds the primes below $n$ by trial division. The divisibility tests take 86\% of the profiled time (Listing~\ref{lst:src-prime-sieve}a, lines~6--11). The hotspot is visible because a second loop tests every candidate. The workload is single-issue because choosing candidates and testing divisors form one algorithm. All 86 correct independent samples use a sieve (median 473$\times$); 75 use NumPy and 13 a \texttt{bytearray}. Small limits caused several errors, one of which only the held-out tests found (Appendix~\ref{app:heldout}).

\begin{listing}[!htbp]
\begin{minipage}[t]{0.47\textwidth}
\textbf{(a) Original}
\begin{lstlisting}[style=code,basicstyle=\tiny\ttfamily]
import math


def prime_sieve(n: int) -> list[int]:
    primes = []
    for candidate in range(2, n):
        is_prime = True
        for divisor in range(2, int(math.sqrt(candidate)) + 1):
            if candidate % divisor == 0:
                is_prime = False
                break
        if is_prime:
            primes.append(candidate)
    return primes
\end{lstlisting}
\end{minipage}\hfill
\begin{minipage}[t]{0.51\textwidth}
\textbf{(b) Fastest correct rewrite: P0F1, Gemma 4, call 3 of 6, 660$\times$}
\begin{lstlisting}[style=best,basicstyle=\tiny\ttfamily]
import numpy as np

def prime_sieve(n: int) -> list[int]:
    if n <= 2:
        return []
    if n == 3:
        return [2]

    k_max = (n - 2) // 2
@<    sieve = np.ones(k_max + 1, dtype=bool)>@

    sieve[0] = False

    limit = int((n - 1)**0.5)

@<    for i in range(3, limit + 1, 2):>@
        idx = (i - 1) // 2
        if sieve[idx]:
@<            sieve[(i * i - 1) // 2 :: i] = False>@

@<    nonzero_indices = np.nonzero(sieve)[0]>@
@<    primes_odd = 2 * nonzero_indices + 1>@

    result = np.empty(len(primes_odd) + 1, dtype=int)
    result[0] = 2
    result[1:] = primes_odd

    return result.tolist()
\end{lstlisting}
\end{minipage}

\caption{\wl{prime\_sieve}: a NumPy sieve over odd numbers replaces trial division, marking multiples with slice assignments.}
\label{lst:src-prime-sieve}
\end{listing}

\subsubsection{\wl{fibonacci\_sum}}

The function sums the first $n$ Fibonacci numbers, each computed by naive recursion. The sizes S, M and L set $n$ to 28, 33 and 35. The recursive calls take all profiled time (Listing~\ref{lst:src-fibonacci-sum}a, lines~2--5). The hotspot is visible because each call makes two further calls. The workload is single-issue because the outer sum only combines their results. The 79 correct independent samples remove the recursion, most by computing $F_{n+1}-1$ (median 63,076$\times$). Another 32 samples returned a NumPy type.

\begin{listing}[!htbp]
\begin{minipage}[t]{0.47\textwidth}
\textbf{(a) Original}
\begin{lstlisting}[style=code,basicstyle=\tiny\ttfamily]
def fibonacci_sum(n: int) -> int:
    def fib(k):
        if k <= 1:
            return k
        return fib(k - 1) + fib(k - 2)

    return sum(fib(i) for i in range(n))
\end{lstlisting}
\end{minipage}\hfill
\begin{minipage}[t]{0.51\textwidth}
\textbf{(b) Fastest correct rewrite: P0F0, Gemma 4, 104{,}154$\times$}
\begin{lstlisting}[style=best,basicstyle=\tiny\ttfamily]
def fibonacci_sum(n: int) -> int:
    if n <= 0:
        return 0
    a, b = 0, 1
    for _ in range(n):
@<        a, b = b, a + b>@
@<    return b - 1>@
\end{lstlisting}
\end{minipage}

\caption{\wl{fibonacci\_sum}: one loop computes $F_{n+1}-1$ instead of summing recursively computed terms.}
\label{lst:src-fibonacci-sum}
\end{listing}

\subsubsection{\wl{naive\_string\_search}}

The function counts the positions where a pattern occurs in random text. Comparing a slice with the pattern at every position takes all profiled time (Listing~\ref{lst:src-naive-string-search}a, lines~4--6). The hotspot is visible because the loop shows this comparison. The workload is single-issue because slicing and comparing form one search. Of 71 correct independent samples, 50 use \texttt{str.find} or \texttt{str.count} (median 225$\times$). The count must include overlapping matches, which a loop over \texttt{str.find} keeps and \texttt{str.count} misses. Another 33 samples mishandled the empty pattern, for which the original returns \texttt{len(text)+1}.

\begin{listing}[!htbp]
\begin{minipage}[t]{0.47\textwidth}
\textbf{(a) Original}
\begin{lstlisting}[style=code,basicstyle=\tiny\ttfamily]
def naive_string_search(text: str, pattern: str) -> int:
    count = 0
    plen = len(pattern)
    for i in range(len(text) - plen + 1):
        if text[i : i + plen] == pattern:
            count += 1
    return count
\end{lstlisting}
\end{minipage}\hfill
\begin{minipage}[t]{0.51\textwidth}
\textbf{(b) Fastest correct rewrite: P0F1, Muse Glimmer, call 1 of 6, 231$\times$}
\begin{lstlisting}[style=best,basicstyle=\tiny\ttfamily]
def naive_string_search(text: str, pattern: str) -> int:
    plen = len(pattern)
    n = len(text)
    if plen == 0:
        return n + 1
    if plen > n:
        return 0

    count = 0
    start = 0
    while True:
@<        idx = text.find(pattern, start)>@
        if idx == -1:
            break
        count += 1
@<        start = idx + 1>@
    return count
\end{lstlisting}
\end{minipage}

\caption{\wl{naive\_string\_search}: repeated \texttt{str.find} calls replace slice comparisons, advancing one character after each match to preserve overlaps.}
\label{lst:src-naive-string-search}
\end{listing}

\subsubsection{\wl{monte\_carlo\_pi}}

The function counts random points that fall inside the unit circle. The loop over points takes all profiled time, split over two lines (84\% and 16\%; Listing~\ref{lst:src-monte-carlo-pi}a, lines~3--5). The hotspot is visible because the loop visits every point. The workload is single-issue because testing and counting form one calculation. All 20 correct independent samples use NumPy (median 1.41$\times$). Of 124 failed samples, 123 computed the correct value but returned a \texttt{numpy.float64} (Listing~\ref{lst:type-failure}).

\begin{listing}[!htbp]
\begin{minipage}[t]{0.47\textwidth}
\textbf{(a) Original}
\begin{lstlisting}[style=code,basicstyle=\tiny\ttfamily]
def monte_carlo_pi(xs: list[float], ys: list[float]) -> float:
    inside = 0
    for i in range(len(xs)):
        if xs[i] * xs[i] + ys[i] * ys[i] <= 1.0:
            inside += 1
    return round(4.0 * inside / len(xs), 5)
\end{lstlisting}
\end{minipage}\hfill
\begin{minipage}[t]{0.51\textwidth}
\textbf{(b) Fastest correct rewrite: P0F1, gpt-oss, call 5 of 6, 2.4$\times$}
\begin{lstlisting}[style=best,basicstyle=\tiny\ttfamily]
import numpy as np
from array import array

def monte_carlo_pi(xs: list[float], ys: list[float]) -> float:
    len_samples = len(xs)
@<    xs_buf = array('d', xs)>@
@<    ys_buf = array('d', ys)>@

@<    xs_arr = np.frombuffer(xs_buf, dtype=np.float64, count=len_samples)>@
@<    ys_arr = np.frombuffer(ys_buf, dtype=np.float64, count=len_samples)>@

@<    inside = np.count_nonzero(xs_arr * xs_arr + ys_arr * ys_arr <= 1.0)>@

    pi_est = 4.0 * inside / len_samples

    return float(round(pi_est, 5))
\end{lstlisting}
\end{minipage}

\caption{\wl{monte\_carlo\_pi}: NumPy counts points inside the circle using views of \texttt{array} buffers, avoiding a second input copy.}
\label{lst:src-monte-carlo-pi}
\end{listing}

\subsubsection{\wl{repeated\_hashing}}

The function hashes a byte string repeatedly with SHA-256. The hashing call takes all profiled time (Listing~\ref{lst:src-repeated-hashing}a, lines~5--6). The hotspot is visible because the loop calls the hash function directly. The workload is single-issue because it repeats one operation. It serves as a control, because this work already runs in native code. The 118 correct independent samples make small changes, such as storing \texttt{hashlib.sha256} in a local name. All of them stay within 4\% of the original (median 1.03$\times$). Most of the 26 failed samples misused the \texttt{hashlib} interface.

\begin{listing}[!htbp]
\begin{minipage}[t]{0.47\textwidth}
\textbf{(a) Original}
\begin{lstlisting}[style=code,basicstyle=\tiny\ttfamily]
import hashlib


def repeated_hashing(data: bytes, n: int) -> str:
    for _ in range(n):
        data = hashlib.sha256(data).digest()
    return data.hex()
\end{lstlisting}
\end{minipage}\hfill
\begin{minipage}[t]{0.51\textwidth}
\textbf{(b) Fastest correct rewrite: P0F0, Qwen3.8, 1.0$\times$}
\begin{lstlisting}[style=best,basicstyle=\tiny\ttfamily]
import hashlib

def repeated_hashing(data: bytes, n: int) -> str:
@<    sha256 = hashlib.sha256>@
    for _ in range(n):
@<        data = sha256(data).digest()>@
    return data.hex()
\end{lstlisting}
\end{minipage}

\caption{\wl{repeated\_hashing}: binding \texttt{hashlib.sha256} to a local name leaves the native hashing work unchanged, with a speedup of about 1$\times$.}
\label{lst:src-repeated-hashing}
\end{listing}

\subsubsection{\wl{data\_pipeline}}

The function parses CSV lines, groups the records by category and reports statistics for each group. Building category names one character at a time takes 49\% of the profiled time (Listing~\ref{lst:src-data-pipeline}a, lines~9--11), followed by grouping and statistics. The hotspots are visible because each stage is an explicit loop. The workload is multi-issue because parsing, grouping, ordering and formatting can each be changed separately. The seven correct independent samples group the records in one pass (median 2.00$\times$). Of 137 failed samples, 100 returned a different string on the main input. All 40 that we ran again returned the original lines in a different order. Python's stable sort orders tied categories differently from the original selection sort (Listing~\ref{lst:mismatch-pipeline}).

\begin{listing}[!htbp]
\begin{minipage}[t]{0.47\textwidth}
\textbf{(a) Original}
\begin{lstlisting}[style=code,basicstyle=\tiny\ttfamily]
def data_pipeline(raw_lines: list[str]) -> str:
    records = []
    for line in raw_lines:
        parts = line.split(",")
        id_ = int(parts[0])
        value = float(parts[1])
        raw_cat = parts[2]
        cat = ""
        for ch in raw_cat:
            if ch != " ":
                cat += ch.upper()
        records.append((id_, value, cat))

    groups = {}
    for id_, value, cat in records:
        if cat not in groups:
            groups[cat] = {"count": 0, "total": 0.0, "sum_sq": 0.0,
                           "min": value, "max": value}
        g = groups[cat]
        g["count"] += 1
        g["total"] += value
        g["sum_sq"] += value * value
        if value < g["min"]:
            g["min"] = value
        if value > g["max"]:
            g["max"] = value

    stats = []
    for cat in groups:
        g = groups[cat]
        avg = g["total"] / g["count"]
        variance = g["sum_sq"] / g["count"] - avg * avg
        std = variance ** 0.5 if variance > 0 else 0.0
        stats.append((cat, g["count"], avg, std, g["min"], g["max"]))

    for i in range(len(stats)):
        max_idx = i
        for j in range(i + 1, len(stats)):
            if stats[j][1] > stats[max_idx][1]:
                max_idx = j
        stats[i], stats[max_idx] = stats[max_idx], stats[i]

    report = ""
    for cat, count, avg, std, mn, mx in stats:
        report += f"{cat}: n={count}, avg={avg:.4f}, std={std:.4f}, range=[{mn:.4f},{mx:.4f}]\n"

    return report.strip()
\end{lstlisting}
\end{minipage}\hfill
\begin{minipage}[t]{0.51\textwidth}
\textbf{(b) Fastest correct rewrite: P1F1, Gemma 4, call 1 of 6, 2.7$\times$}
\begin{lstlisting}[style=best,basicstyle=\tiny\ttfamily]
import numpy as np

def data_pipeline(raw_lines: list[str]) -> str:
    if not raw_lines:
        return ""

    groups = {}

    for line in raw_lines:
@<        parts = line.split(",")>@
        val = float(parts[1])

@<        cat = parts[2].replace(" ", "").upper()>@

        if cat not in groups:
@<            groups[cat] = [1, val, val * val, val, val]>@
        else:
@<            g = groups[cat]>@
            g[0] += 1
            g[1] += val
            g[2] += val * val
            if val < g[3]:
                g[3] = val
            elif val > g[4]:
                g[4] = val

    stats_list = []
    for cat, data in groups.items():
        count = data[0]
        total = data[1]
        sum_sq = data[2]
        mn = data[3]
        mx = data[4]

        avg = total / count
        variance = (sum_sq / count) - (avg * avg)
        std = (variance ** 0.5) if variance > 0 else 0.0
        stats_list.append((cat, count, avg, std, mn, mx))

    n_stats = len(stats_list)
    for i in range(n_stats):
        max_idx = i
        for j in range(i + 1, n_stats):
            if stats_list[j][1] > stats_list[max_idx][1]:
                max_idx = j
        stats_list[i], stats_list[max_idx] = stats_list[max_idx], stats_list[i]

    output = []
    for cat, count, avg, std, mn, mx in stats_list:
        output.append(f"{cat}: n={count}, avg={avg:.4f}, std={std:.4f}, range=[{mn:.4f},{mx:.4f}]")

    return "\n".join(output)
\end{lstlisting}
\end{minipage}

\caption{\wl{data\_pipeline}: one pass parses and groups records using string methods. Keeping the selection sort preserves the original tie order.}
\label{lst:src-data-pipeline}
\end{listing}

\subsubsection{\wl{matrix\_stats}}

The function builds a matrix, computes its column means and scales the result, each in a nested loop. These stages take 28\%, 33\% and 36\% of the profiled time (Listing~\ref{lst:src-matrix-stats}a, lines~3--7, 17--21 and 24--29). The hotspots are visible because each stage is an explicit loop. The workload is multi-issue because each stage can be changed separately. All 110 correct independent samples use NumPy reshaping and broadcasting (median 5.56$\times$). Of 34 failed samples, 16 returned wrong values on the main input and 6 mishandled a row that sums to zero.

\begin{listing}[!htbp]
\begin{minipage}[t]{0.47\textwidth}
\textbf{(a) Original}
\begin{lstlisting}[style=code,basicstyle=\tiny\ttfamily]
def matrix_stats(flat_data: list[float], rows: int, cols: int) -> list[float]:
    matrix = []
    for i in range(rows):
        row = []
        for j in range(cols):
            row.append(flat_data[i * cols + j])
        matrix.append(row)

    row_sums = []
    for row in matrix:
        s = 0.0
        for val in row:
            s += val
        row_sums.append(s)

    col_means = []
    for j in range(cols):
        s = 0.0
        for i in range(rows):
            s += matrix[i][j]
        col_means.append(s / rows)

    result = []
    for i in range(rows):
        for j in range(cols):
            if row_sums[i] != 0 and col_means[j] != 0:
                result.append(matrix[i][j] / row_sums[i] * col_means[j])
            else:
                result.append(0.0)

    return result
\end{lstlisting}
\end{minipage}\hfill
\begin{minipage}[t]{0.51\textwidth}
\textbf{(b) Fastest correct rewrite: P1F1, Muse Glimmer, call 4 of 6, 6.8$\times$}
\begin{lstlisting}[style=best,basicstyle=\tiny\ttfamily]
import numpy as np

def matrix_stats(flat_data: list[float], rows: int, cols: int) -> list[float]:
@<    arr = np.fromiter(flat_data, dtype=np.float64, count=rows * cols)>@
@<    mat = arr.reshape(rows, cols)>@

@<    row_sums = mat.sum(axis=1)>@
@<    col_means = mat.mean(axis=0)>@

    row_ok = row_sums != 0
    col_ok = col_means != 0

    row_sums_safe = row_sums.copy()
    row_sums_safe[~row_ok] = 1.0

    out = np.empty_like(mat)
@<    np.divide(mat, row_sums_safe[:, None], out=out)>@
@<    out *= col_means>@

    mask = row_ok[:, None] & col_ok
    if not np.all(mask):
        out[~mask] = 0.0

    return out.reshape(-1).tolist()
\end{lstlisting}
\end{minipage}

\caption{\wl{matrix\_stats}: NumPy reshaping, reductions and broadcasting replace the matrix construction, aggregation and scaling loops.}
\label{lst:src-matrix-stats}
\end{listing}

\subsubsection{\wl{graph\_bfs\_paths}}

The function runs a breadth-first search from several sources on a path graph with random extra edges. Removing the queue head with \texttt{queue.pop(0)} takes 38\% of the profiled time and copies 6.6~GB/s. Checking whether a node was visited takes 31\% (Listing~\ref{lst:src-graph-bfs-paths}a, lines~21--26). The hotspots are visible because the search is written out explicitly. The workload is multi-issue because building the graph, searching it and building the summaries are separate targets. Of 83 correct independent samples, 69 use a \texttt{collections.deque} together with an adjacency dictionary (median 1.40$\times$). Of 61 failed samples, 23 returned wrong values on the main input and 18 returned NumPy types.

\begin{listing}[!htbp]
\begin{minipage}[t]{0.47\textwidth}
\textbf{(a) Original}
\begin{lstlisting}[style=code,basicstyle=\tiny\ttfamily]
def graph_bfs_paths(edges: list[tuple[int, int]], source_nodes: list[int]) -> tuple[float, int, int]:
    adj = {}
    for u, v in edges:
        u_str = f"node_{u}"
        v_str = f"node_{v}"
        if u_str not in adj:
            adj[u_str] = []
        adj[u_str].append(v_str)
        if v_str not in adj:
            adj[v_str] = []
        adj[v_str].append(u_str)

    all_distances = {}
    for src_id in source_nodes:
        src = f"node_{src_id}"
        if src not in adj:
            continue
        visited = {}
        queue = [src]
        visited[src] = 0
        while len(queue) > 0:
            current = queue.pop(0)
            for neighbor in adj.get(current, []):
                if neighbor not in visited:
                    visited[neighbor] = visited[current] + 1
                    queue.append(neighbor)
        all_distances[src] = visited

    total_dist = 0
    path_count = 0
    summary_len = 0
    for src in sorted(all_distances.keys()):
        dists = all_distances[src]
        for dst in sorted(dists.keys()):
            d = dists[dst]
            total_dist += d
            path_count += 1
            entry = f"{src}->{dst}:{d},"
            summary_len += len(entry)

    avg_dist = total_dist / path_count if path_count > 0 else 0.0
    return (round(avg_dist, 5), path_count, summary_len)
\end{lstlisting}
\end{minipage}\hfill
\begin{minipage}[t]{0.51\textwidth}
\textbf{(b) Fastest correct rewrite: P0F1, Muse Glimmer, call 6 of 6, 3.5$\times$}
\begin{lstlisting}[style=best,basicstyle=\tiny\ttfamily]
from collections import deque

def graph_bfs_paths(edges: list[tuple[int, int]], source_nodes: list[int]) -> tuple[float, int, int]:
    nodes_set = set()
    for u, v in edges:
        nodes_set.add(u)
        nodes_set.add(v)
    for s in source_nodes:
        nodes_set.add(s)

    nodes = list(nodes_set)
@<    node_to_idx = {node: i for i, node in enumerate(nodes)}>@
    n = len(nodes)

@<    node_str_len = [5 + len(str(node)) for node in nodes]>@

    adj = [[] for _ in range(n)]
    for u, v in edges:
        iu = node_to_idx[u]
        iv = node_to_idx[v]
        adj[iu].append(iv)
        adj[iv].append(iu)

    total_dist = 0
    path_count = 0
    summary_len = 0

    dist = [-1] * n
    touched = []
@<    dq = deque()>@
    append = dq.append
    popleft = dq.popleft

    adj_local = adj
    node_len_local = node_str_len
    node_to_idx_local = node_to_idx
    dist_local = dist

    dist_len = [len(str(i)) for i in range(n + 1)]

    for src_id in source_nodes:
        idx = node_to_idx_local.get(src_id)
        if idx is None:
            continue
        neigh = adj_local[idx]
        if not neigh:
            continue

        src_len = node_len_local[idx]

        dq.clear()
        touched.clear()

        dist_local[idx] = 0
        touched.append(idx)
        append(idx)

        path_count += 1
        summary_len += src_len + src_len + dist_len[0] + 4

        while dq:
@<            cur = popleft()>@
            cur_dist = dist_local[cur]
            next_dist = cur_dist + 1
            dl = dist_len[next_dist] if next_dist <= n else len(str(next_dist))
            for nb in adj_local[cur]:
                if dist_local[nb] == -1:
                    dist_local[nb] = next_dist
                    touched.append(nb)
                    append(nb)
                    total_dist += next_dist
                    path_count += 1
@<                    summary_len += src_len + node_len_local[nb] + dl + 4>@

        for v in touched:
            dist_local[v] = -1

    avg_dist = total_dist / path_count if path_count else 0.0
    return (round(avg_dist, 5), path_count, summary_len)
\end{lstlisting}
\end{minipage}

\caption{\wl{graph\_bfs\_paths}: integer node indices and a \texttt{deque} simplify the search. Precomputed lengths avoid constructing summary strings.}
\label{lst:src-graph-bfs-paths}
\end{listing}

\subsubsection{\wl{particle\_simulation}}

The function finds pairs of points closer than a threshold and summarizes them. Building the distance matrix of all pairs takes 87\% of the profiled time (Listing~\ref{lst:src-particle-simulation}a, lines~5--7). The hotspot is visible because nested loops compute every distance. The workload is multi-issue because computing distances, selecting pairs and summarizing them are separate stages. The 70 correct independent samples compute the distances with NumPy broadcasting (median 14.3$\times$). Of 74 failed samples, 33 returned NumPy types and 15 raised an \texttt{IndexError} because of array shapes.

\begin{listing}[!htbp]
\begin{minipage}[t]{0.47\textwidth}
\textbf{(a) Original}
\begin{lstlisting}[style=code,basicstyle=\tiny\ttfamily]
def particle_simulation(positions: list[tuple[float, float]], threshold: float) -> tuple[int, float, int, float]:
    n = len(positions)

    distances = []
    for i in range(n):
        row = []
        for j in range(n):
            dx = positions[i][0] - positions[j][0]
            dy = positions[i][1] - positions[j][1]
            dist = (dx * dx + dy * dy) ** 0.5
            row.append(dist)
        distances.append(row)

    close_pairs = []
    for i in range(n):
        for j in range(i + 1, n):
            if distances[i][j] < threshold:
                close_pairs.append((i, j, distances[i][j]))

    neighbor_counts = [0] * n
    total_close_dist = 0.0
    for i, j, d in close_pairs:
        neighbor_counts[i] += 1
        neighbor_counts[j] += 1
        total_close_dist += d

    max_neighbors = 0
    total_neighbors = 0
    for c in neighbor_counts:
        if c > max_neighbors:
            max_neighbors = c
        total_neighbors += c

    avg_close_dist = total_close_dist / len(close_pairs) if close_pairs else 0.0
    avg_neighbors = total_neighbors / n if n > 0 else 0.0

    return (len(close_pairs), round(avg_close_dist, 5),
            max_neighbors, round(avg_neighbors, 5))
\end{lstlisting}
\end{minipage}\hfill
\begin{minipage}[t]{0.51\textwidth}
\textbf{(b) Fastest correct rewrite: P0F1, Muse Glimmer, call 4 of 6, 43.8$\times$}
\begin{lstlisting}[style=best,basicstyle=\tiny\ttfamily]
import numpy as np

def particle_simulation(positions: list[tuple[float, float]], threshold: float) -> tuple[int, float, int, float]:
    arr = np.asarray(positions, dtype=np.float64)
    n = arr.shape[0]
    if n == 0:
        return (0, 0.0, 0, 0.0)

    neighbor_counts = np.zeros(n, dtype=np.int64)
    total_close_dist = 0.0
    count = 0

    thr = float(threshold)
    thr2 = thr * thr
@<    for i in range(n - 1):>@
        xi = arr[i, 0]
        yi = arr[i, 1]
@<        xj = arr[i + 1:, 0]>@
@<        yj = arr[i + 1:, 1]>@
        dx = xi - xj
        dy = yi - yj
@<        d2 = dx * dx + dy * dy>@
@<        mask = d2 < thr2>@
        c = np.count_nonzero(mask)
        if c:
            sel_d2 = d2[mask]
            sel_dists = np.sqrt(sel_d2)
            total_close_dist += float(sel_dists.sum())
            count += int(c)
            neighbor_counts[i] += c
            neighbor_counts[i + 1:][mask] += 1

    max_neighbors = int(neighbor_counts.max())
    total_neighbors = int(neighbor_counts.sum())
    avg_close_dist = total_close_dist / count if count else 0.0
    avg_neighbors = total_neighbors / n if n > 0 else 0.0

    return (count, round(avg_close_dist, 5), max_neighbors, round(avg_neighbors, 5))
\end{lstlisting}
\end{minipage}

\caption{\wl{particle\_simulation}: NumPy processes each pair once, comparing squared distances and taking square roots only for close pairs.}
\label{lst:src-particle-simulation}
\end{listing}

\FloatBarrier
\subsection{Hidden-Hotspot Workloads}

\subsubsection{\wl{dedupe\_events}}

The function removes duplicate events, drawn from $n/4$ users. The check \texttt{all(existing != key for existing in seen)} takes all profiled time (Listing~\ref{lst:src-dedupe-events}a, line~18). The hotspot is hidden because this short expression scans a growing list for every event, while the longer code that builds the keys (lines~7--12) takes no measured time. The workload is single-issue because the scan is its only large cost. Of 103 correct independent samples, 101 use a set (median 690$\times$).

\begin{listing}[!htbp]
\begin{minipage}[t]{0.47\textwidth}
\textbf{(a) Original}
\begin{lstlisting}[style=code,basicstyle=\tiny\ttfamily]
def dedupe_events(events: list[tuple[int, str]]) -> list[tuple[int, str]]:
    allowed = ["Login", "Logout", "View", "Click", "Purchase", "Refund", "Search",
               "Share", "Like", "Comment", "Upload", "Download", "Follow",
               "Unfollow", "Report", "Invite", "Update", "Delete", "Restore", "Archive"]
    canonical = {}
    for name in allowed:
        key = ""
        for ch in name:
            if ch.isalpha():
                key += ch.lower()
        canonical[name] = key
    seen = []
    result = []
    for user_id, kind in events:
        if kind not in canonical:
            continue
        key = (user_id, canonical[kind])
        if all(existing != key for existing in seen):
            seen.append(key)
            result.append(key)
    return result
\end{lstlisting}
\end{minipage}\hfill
\begin{minipage}[t]{0.51\textwidth}
\textbf{(b) Fastest correct rewrite: P0F1, gpt-oss, call 4 of 6, 740$\times$}
\begin{lstlisting}[style=best,basicstyle=\tiny\ttfamily]
import string

_ALLOWED_KINDS = (
    "Login", "Logout", "View", "Click", "Purchase", "Refund", "Search",
    "Share", "Like", "Comment", "Upload", "Download", "Follow",
    "Unfollow", "Report", "Invite", "Update", "Delete", "Restore", "Archive"
)
@<_CANONICAL_MAP = {k: k.lower() for k in _ALLOWED_KINDS}>@

def dedupe_events(events: list[tuple[int, str]]) -> list[tuple[int, str]]:
@<    seen = set()>@
    result = []

    _canonical_get = _CANONICAL_MAP.get
    _seen_add = seen.add
    _result_append = result.append

    for user_id, kind in events:
        key_suffix = _canonical_get(kind)
        if key_suffix is None:
            continue
        key = (user_id, key_suffix)
@<        if key not in seen:>@
            _seen_add(key)
            _result_append(key)

    return result
\end{lstlisting}
\end{minipage}

\caption{\wl{dedupe\_events}: a \texttt{set} replaces repeated list scans, and canonical event names are computed once outside the function.}
\label{lst:src-dedupe-events}
\end{listing}

\subsubsection{\wl{rolling\_median}}

The function computes the median of every window of 301 values and then smooths the medians. A helper copies and sorts every window with \texttt{sorted(xs)}, which takes 89\% of the profiled time (Listing~\ref{lst:src-rolling-median}a, lines~2--7). The hotspot is hidden because this work sits in a short helper, while the more prominent smoothing loop (lines~14--19) takes about 5\%. The workload is single-issue because sorting the windows is its only large cost. Of 66 correct independent samples, 49 build NumPy sliding windows, but 64 still sort each window. Only six use \texttt{np.partition} (median 5.25$\times$). An edge case with a window longer than the input made 43 samples raise a \texttt{ValueError}.

\begin{listing}[!htbp]
\begin{minipage}[t]{0.47\textwidth}
\textbf{(a) Original}
\begin{lstlisting}[style=code,basicstyle=\tiny\ttfamily]
def rolling_median(values: list[float], window: int) -> list[float]:
    def median(xs):
        s = sorted(xs)
        mid = len(s) // 2
        if len(s) % 2 == 1:
            return s[mid]
        return (s[mid - 1] + s[mid]) / 2.0

    medians = []
    for i in range(len(values) - window + 1):
        medians.append(median(values[i:i + window]))
    kernel = [0.25, 0.5, 0.25]
    smoothed = []
    for i in range(len(medians)):
        acc = 0.0
        for k in range(len(kernel)):
            j = min(max(i + k - 1, 0), len(medians) - 1)
            acc += kernel[k] * medians[j]
        smoothed.append(acc)
    return smoothed
\end{lstlisting}
\end{minipage}\hfill
\begin{minipage}[t]{0.51\textwidth}
\textbf{(b) Fastest correct rewrite: P1F1, Muse Glimmer, call 2 of 6, 16.0$\times$}
\begin{lstlisting}[style=best,basicstyle=\tiny\ttfamily]
import numpy as np

def rolling_median(values: list[float], window: int) -> list[float]:
    n = len(values)
    if window <= 0 or n < window:
        return []
    arr = np.asarray(values, dtype=np.float64)
    try:
@<        windows = np.lib.stride_tricks.sliding_window_view(arr, window)>@
    except AttributeError:
        windows = np.stack([arr[i:i+window] for i in range(n - window + 1)])
    k = window
    mid = k // 2
@<    part = np.partition(windows, mid, axis=1)>@
    if k & 1:
        medians = part[:, mid]
    else:
        medians = (part[:, mid - 1] + part[:, mid]) * 0.5
    padded = np.pad(medians, (1, 1), mode='edge')
    smoothed = 0.25 * padded[:-2] + 0.5 * padded[1:-1] + 0.25 * padded[2:]
    return smoothed.tolist()
\end{lstlisting}
\end{minipage}

\caption{\wl{rolling\_median}: NumPy window views and \texttt{np.partition} replace sorting each window. Listing~\ref{lst:loop-example-rolling} shows the optimization sequence.}
\label{lst:src-rolling-median}
\end{listing}

\subsubsection{\wl{stack\_frames}}

The function stacks frames of floats into an array, then centers, scales and sums its columns. Calling \texttt{np.vstack} once for every frame takes 97\% of the profiled time, including 77\% system time, and copies 1.6~GB/s (Listing~\ref{lst:src-stack-frames}a, lines~7--8). The hotspot is hidden because this familiar NumPy call copies the growing array every time. The workload is single-issue because the later calculations are cheap. Of 109 correct independent samples, 93 build the array in one call (median 201$\times$). Return types caused 24 failures, and the held-out tests rejected ten further rewrites (Appendix~\ref{app:heldout}).

\begin{listing}[!htbp]
\begin{minipage}[t]{0.47\textwidth}
\textbf{(a) Original}
\begin{lstlisting}[style=code,basicstyle=\tiny\ttfamily]
def stack_frames(frames: list[list[float]]) -> list[float]:
    import numpy as np
    if not frames:
        return []
    width = len(frames[0])
    stacked = np.empty((0, width))
    for frame in frames:
        stacked = np.vstack([stacked, np.asarray(frame, dtype=float)])
    centered = stacked - stacked.mean(axis=0)
    spread = np.abs(centered).max(axis=0)
    spread[spread == 0] = 1.0
    return [float(v) for v in (centered / spread).sum(axis=0)]
\end{lstlisting}
\end{minipage}\hfill
\begin{minipage}[t]{0.51\textwidth}
\textbf{(b) Fastest correct rewrite: P1F1, Muse Glimmer, call 6 of 6, 218$\times$}
\begin{lstlisting}[style=best,basicstyle=\tiny\ttfamily]
def stack_frames(frames: list[list[float]]) -> list[float]:
    import numpy as np
    if not frames:
        return []
@<    arr = np.asarray(frames, dtype=np.float64)>@
    if arr.size == 0:
        return []
    mean = arr.mean(axis=0)
@<    arr -= mean>@
    max_vals = arr.max(axis=0)
    min_vals = arr.min(axis=0)
    spread = np.maximum(max_vals, -min_vals)
    spread[spread == 0.0] = 1.0
@<    arr /= spread>@
    s = arr.sum(axis=0)
    return [float(v) for v in s]
\end{lstlisting}
\end{minipage}

\caption{\wl{stack\_frames}: one array conversion replaces repeated \texttt{np.vstack} calls, followed by centering and scaling in place.}
\label{lst:src-stack-frames}
\end{listing}

\subsubsection{\wl{build\_report}}

The function formats rows of names, quantities and prices into a text report. Appending to a string stored in a dictionary takes all profiled time, including 83\% system time, and copies 2.4~GB/s (Listing~\ref{lst:src-build-report}a, line~6). The hotspot is hidden because the append looks like a small update but copies the whole report so far, while the unusual header loop (lines~8--11) takes no measured time. The workload is single-issue because growing the string is its only large cost. Of 91 correct independent samples, 90 collect the lines in a list and join them (median 38.6$\times$). The static check wrongly rejected 19 samples that used \texttt{np.char.add}.

\begin{listing}[!htbp]
\begin{minipage}[t]{0.47\textwidth}
\textbf{(a) Original}
\begin{lstlisting}[style=code,basicstyle=\tiny\ttfamily]
def build_report(rows: list[tuple[str, int, float]]) -> str:
    state = {"text": "", "count": 0, "total": 0.0}
    for name, qty, price in rows:
        state["count"] += 1
        state["total"] += qty * price
        state["text"] += f"{name:<12}{qty:>6}{price:>10.2f}\n"
    header = ""
    for column in ("item", "qty", "price"):
        for ch in column:
            header += ch.upper()
        header += "\t"
    return header.rstrip("\t") + "\n" + state["text"] + f"rows={state['count']} total={state['total']:.2f}"
\end{lstlisting}
\end{minipage}\hfill
\begin{minipage}[t]{0.51\textwidth}
\textbf{(b) Fastest correct rewrite: P1F1, Muse Glimmer, call 2 of 6, 63.5$\times$}
\begin{lstlisting}[style=best,basicstyle=\tiny\ttfamily]
import numpy as np

def build_report(rows: list[tuple[str, int, float]]) -> str:
    if not rows:
        header = "ITEM\tQTY\tPRICE"
        return f"{header}\nrows=0 total=0.00"

    qty_arr = np.fromiter((r[1] for r in rows), dtype=np.int64, count=len(rows))
    price_arr = np.fromiter((r[2] for r in rows), dtype=np.float64, count=len(rows))
    total = float(np.dot(qty_arr, price_arr))
    count = len(rows)

@<    parts = []>@
    app = parts.append
@<    fmt = "%-12s%6d%10.2f\n">@
    for name, qty, price in rows:
@<        app(fmt % (name, qty, price))>@

    header = "ITEM\tQTY\tPRICE"
@<    text = "".join(parts)>@
    return f"{header}\n{text}rows={count} total={total:.2f}"
\end{lstlisting}
\end{minipage}

\caption{\wl{build\_report}: rows formatted with a fixed format string are collected and joined once, avoiding repeated string copying. Listing~\ref{lst:loop-example} shows the optimization sequence.}
\label{lst:src-build-report}
\end{listing}

\subsubsection{\wl{inventory\_report}}

The function totals orders by month and by product, using a catalog of 1,520 entries that lists 20 products twice. A generator expression that scans the catalog for every price takes 96\% of the profiled time (Listing~\ref{lst:src-inventory-report}a, line~4). The hotspot is hidden because this short expression repeats a full scan, while the unusual monthly loop (lines~7--9) only does linear work. The workload is multi-issue because the lookup, the intermediate records, the totals and the formatting can each be changed separately. All six correct independent samples use a dictionary that keeps the first price of each product (median 73.3$\times$). Of 138 failed samples, 117 returned a different string on the main input. All of these also used a dictionary, but 110 kept the last price instead (Listing~\ref{lst:mismatch-inventory}).

\begin{listing}[!htbp]
\begin{minipage}[t]{0.47\textwidth}
\textbf{(a) Original}
\begin{lstlisting}[style=code,basicstyle=\tiny\ttfamily]
def inventory_report(orders: list[tuple[str, int]], catalog: list[tuple[str, float]]) -> str:
    revenue = []
    for sku, qty in orders:
        price = next((p for s, p in catalog if s == sku), 0.0)
        revenue.append((sku, qty * price))
    monthly = [0.0] * 12
    for month in range(12):
        for k in range(month, len(revenue), 12):
            monthly[month] += revenue[k][1]
    totals = {}
    for sku, amount in revenue:
        totals[sku] = totals.get(sku, 0.0) + amount
    lines = []
    for sku, _ in catalog:
        if sku in totals:
            lines.append(f"{sku}:{totals[sku]:.2f}")
    lines.append("monthly:" + ",".join(f"{m:.2f}" for m in monthly))
    return "\n".join(lines)
\end{lstlisting}
\end{minipage}\hfill
\begin{minipage}[t]{0.51\textwidth}
\textbf{(b) Fastest correct rewrite: P1F0, Muse Glimmer, 74.7$\times$}
\begin{lstlisting}[style=best,basicstyle=\tiny\ttfamily]
def inventory_report(orders: list[tuple[str, int]], catalog: list[tuple[str, float]]) -> str:
    catalog_map = {}
    for s, p in catalog:
@<        if s not in catalog_map:>@
@<            catalog_map[s] = p>@

    monthly = [0.0] * 12
    totals = {}
    get = catalog_map.get

    for i, (sku, qty) in enumerate(orders):
        price = get(sku, 0.0)
        amt = qty * price
@<        monthly[i % 12] += amt>@
@<        totals[sku] = totals.get(sku, 0.0) + amt>@

    lines = []
    totals_get = totals.get
    append = lines.append
    for sku, _ in catalog:
        v = totals_get(sku)
        if v is not None:
            append(f"{sku}:{v:.2f}")

    monthly_str = ",".join(f"{m:.2f}" for m in monthly)
    append("monthly:" + monthly_str)
    return "\n".join(lines)
\end{lstlisting}
\end{minipage}

\caption{\wl{inventory\_report}: a dictionary preserves each product's first price, and one pass computes monthly and per-product totals.}
\label{lst:src-inventory-report}
\end{listing}

\subsubsection{\wl{sessionize}}

The function splits clicks into sessions and counts the pages in each session. The clicks come from random users and from 15 bots with long sessions. List concatenation copies the current session on every click and takes 63\% of the profiled time (Listing~\ref{lst:src-sessionize}a, line~9). Sorting takes another 25\% (line~2). The hotspot is hidden because the concatenation looks cheap beside the nested counting loops (lines~16--21). The workload is multi-issue because sorting, building sessions and counting pages are separate targets. The 47 correct independent samples append to lists and count pages with counters (median 3.20$\times$). Of 97 failed samples, 28 returned NumPy types and 12 raised a \texttt{KeyError} on the page \texttt{about}, which the original does not count.

\begin{listing}[!htbp]
\begin{minipage}[t]{0.47\textwidth}
\textbf{(a) Original}
\begin{lstlisting}[style=code,basicstyle=\tiny\ttfamily]
def sessionize(clicks: list[tuple[int, int, str]], gap: int) -> list[tuple[int, int, int, str]]:
    ordered = sorted(clicks, key=lambda c: (c[0], c[1]))
    sessions = []
    current = []
    for user, ts, page in ordered:
        if current and (user != current[-1][0] or ts - current[-1][1] > gap):
            sessions.append(current)
            current = []
        current = current + [(user, ts, page)]
    if current:
        sessions.append(current)
    page_types = ["home", "search", "product", "cart", "checkout", "help"]
    summary = []
    for session in sessions:
        counts = []
        for p in page_types:
            c = 0
            for _, _, page in session:
                if page == p:
                    c += 1
            counts.append(c)
        top = page_types[counts.index(max(counts))]
        summary.append((session[0][0], session[0][1], len(session), top))
    return summary
\end{lstlisting}
\end{minipage}\hfill
\begin{minipage}[t]{0.51\textwidth}
\textbf{(b) Fastest correct rewrite: P1F1, Muse Glimmer, call 3 of 6, 9.1$\times$}
\begin{lstlisting}[style=best,basicstyle=\tiny\ttfamily]
import numpy as np

def sessionize(clicks: list[tuple[int, int, str]], gap: int) -> list[tuple[int, int, int, str]]:
    if not clicks:
        return []

    n = len(clicks)
    users = np.empty(n, dtype=np.int64)
    ts = np.empty(n, dtype=np.int64)
    pages = np.empty(n, dtype=object)
    for i, (u, t, p) in enumerate(clicks):
        users[i] = u
        ts[i] = t
        pages[i] = p

@<    order = np.lexsort((ts, users))>@
    users = users[order]
    ts = ts[order]
    pages = pages[order]

    diff_user = users[1:] != users[:-1]
    diff_gap = ts[1:] - ts[:-1] > gap
    boundary = np.empty(n, dtype=bool)
    boundary[0] = True
@<    boundary[1:] = diff_user | diff_gap>@

@<    session_id = np.cumsum(boundary) - 1>@
    n_sessions = int(session_id[-1] + 1)

    first_user = users[boundary]
    first_ts = ts[boundary]
@<    lengths = np.bincount(session_id)>@

    page_types = ("home", "search", "product", "cart", "checkout", "help")
    page_to_idx = {p: i for i, p in enumerate(page_types)}
    page_idx = np.array([page_to_idx.get(p, -1) for p in pages], dtype=np.int8)

    counts = np.zeros((n_sessions, 6), dtype=np.int32)
    for k in range(6):
        mask = page_idx == k
        if np.any(mask):
@<            cnt = np.bincount(session_id[mask], minlength=n_sessions)>@
            if cnt.size < n_sessions:
                cnt = np.pad(cnt, (0, n_sessions - cnt.size))
            counts[:, k] = cnt[:n_sessions]

    top_idx = np.argmax(counts, axis=1)
    tops = [page_types[i] for i in top_idx]

    res = []
    append = res.append
    for u, t, l, top in zip(first_user, first_ts, lengths, tops):
        append((int(u), int(t), int(l), top))
    return res
\end{lstlisting}
\end{minipage}

\caption{\wl{sessionize}: NumPy sorts clicks, identifies session boundaries and counts pages, replacing list concatenation and nested counting loops.}
\label{lst:src-sessionize}
\end{listing}

\subsubsection{\wl{feature\_transform}}

The function transforms an array of values and counts them in histogram bins. The Python function that \texttt{np.vectorize} calls takes over 70\% of the profiled time (Listing~\ref{lst:src-feature-transform}a, lines~5--10 and~15). The hotspot is hidden because \texttt{np.vectorize} looks like array code but calls Python once for each element, while the explicit bin loop (lines~17--19) draws attention. The workload is multi-issue because the transform and the bin counts are separate targets. Of 44 correct independent samples, 27 remove \texttt{np.vectorize} and 41 change the bin loop, for example with \texttt{np.histogram} or \texttt{np.searchsorted} (median 4.15$\times$). Values exactly on bin edges caused 60 failures.

\begin{listing}[!htbp]
\begin{minipage}[t]{0.47\textwidth}
\textbf{(a) Original}
\begin{lstlisting}[style=code,basicstyle=\tiny\ttfamily]
def feature_transform(values: list[float], edges: list[float]) -> list[float]:
    import math
    import numpy as np

    def transform(x):
        if x < 0:
            return -math.log1p(-x)
        if x < 1:
            return x * x
        return math.sqrt(x)

    if not values:
        return [0.0, 0.0]
    arr = np.asarray(values, dtype=float)
    scaled = np.vectorize(transform, otypes=[float])(arr)
    counts = []
    for b in range(len(edges) - 1):
        mask = (scaled >= edges[b]) & (scaled < edges[b + 1])
        counts.append(int(mask.sum()))
    cumulative = np.cumsum(counts)
    total = len(scaled)
    return [float(scaled.mean()), float(scaled.std())] + [float(c) / total for c in cumulative]
\end{lstlisting}
\end{minipage}\hfill
\begin{minipage}[t]{0.51\textwidth}
\textbf{(b) Fastest correct rewrite: P1F1, Gemma 4, call 3 of 6, 4.9$\times$}
\begin{lstlisting}[style=best,basicstyle=\tiny\ttfamily]
import numpy as np

def feature_transform(values: list[float], edges: list[float]) -> list[float]:
    if not values:
        return [0.0, 0.0]

    arr = np.fromiter(values, dtype=float)
    n = len(arr)

    scaled = np.empty(n, dtype=float)

@<    mask_neg = arr < 0>@
@<    mask_mid = (arr >= 0) & (arr < 1)>@
@<    mask_pos = ~mask_neg & ~mask_mid>@

@<    scaled[mask_neg] = -np.log1p(-arr[mask_neg])>@
@<    scaled[mask_mid] = arr[mask_mid] * arr[mask_mid]>@
@<    scaled[mask_pos] = np.sqrt(arr[mask_pos])>@

    mean_val = float(np.mean(scaled))
    std_val = float(np.std(scaled))

    sorted_scaled = np.sort(scaled)
    edges_arr = np.array(edges, dtype=float)

@<    indices = np.searchsorted(sorted_scaled, edges_arr, side='left')>@

    base_idx = indices[0]
    cumulative_counts = indices[1:] - base_idx

    res = [mean_val, std_val]
    total = float(n)

    res.extend((cumulative_counts / total).tolist())

    return res
\end{lstlisting}
\end{minipage}

\caption{\wl{feature\_transform}: array masks replace \texttt{np.vectorize}, and \texttt{np.searchsorted} on sorted values replaces repeated bin scans.}
\label{lst:src-feature-transform}
\end{listing}

\subsubsection{\wl{parse\_log\_window}}

The function counts warnings and errors per minute in a log. Calls to \texttt{datetime.strptime} take 60\% and calls to \texttt{strftime} 25\% of the profiled time (Listing~\ref{lst:src-parse-log-window}a, lines~7 and~11). The hotspot is hidden because these familiar calls look cheaper than the counting and sorting code. The workload is multi-issue because parsing, formatting, counting and ordering are separate targets. All 15 correct independent samples keep \texttt{datetime.strptime} (median 0.99$\times$). In 89 samples, parsing at fixed positions failed on an unpadded timestamp. Loops repaired this error by splitting and padding the fields (Listing~\ref{lst:mismatch-log}).

\begin{listing}[!htbp]
\begin{minipage}[t]{0.47\textwidth}
\textbf{(a) Original}
\begin{lstlisting}[style=code,basicstyle=\tiny\ttfamily]
def parse_log_window(lines: list[str]) -> list[tuple[str, str, int]]:
    from datetime import datetime
    levels = ["DEBUG", "INFO", "WARN", "ERROR", "FATAL"]
    entries = []
    for line in lines:
        stamp, level, _ = line.split(" | ", 2)
        moment = datetime.strptime(stamp, "%Y-%m-%d %H:%M:%S")
        entries.append((moment.replace(second=0), level))
    counts = {}
    for minute, level in entries:
        key = minute.strftime("%Y-%m-%d %H:%M")
        if key not in counts:
            counts[key] = {lv: 0 for lv in levels}
        counts[key][level] += 1
    flagged = []
    for key in sorted(counts):
        for lv in levels[2:]:
            if counts[key][lv] > 0:
                flagged.append((key, lv, counts[key][lv]))
    flagged.sort(key=lambda r: (-r[2], r[0], r[1]))
    return flagged[:50]
\end{lstlisting}
\end{minipage}\hfill
\begin{minipage}[t]{0.51\textwidth}
\textbf{(b) Fastest correct rewrite: P1F1, Gemma 4, call 4 of 6, 14.3$\times$}
\begin{lstlisting}[style=best,basicstyle=\tiny\ttfamily]
from datetime import datetime
from collections import defaultdict

def parse_log_window(lines: list[str]) -> list[tuple[str, str, int]]:
    counts = defaultdict(int)

    target_levels = {"WARN", "ERROR", "FATAL"}

    for line in lines:
        try:
            parts = line.split(" | ", 2)
            if len(parts) < 2:
                continue

            stamp_str = parts[0]
            level = parts[1]

            if level not in target_levels:
                continue

@<            date_part, time_part = stamp_str.split(" ")>@

            date_subparts = date_part.split("-")
            year = date_subparts[0]
@<            month = date_subparts[1].zfill(2)>@
@<            day = date_subparts[2].zfill(2)>@

            time_subparts = time_part.split(":")
@<            hour = time_subparts[0].zfill(2)>@
@<            minute = time_subparts[1].zfill(2)>@

@<            minute_key = f"{year}-{month}-{day} {hour}:{minute}">@

            counts[(minute_key, level)] += 1

        except (ValueError, IndexError):
            continue

    flagged = []
    for (minute, level), count in counts.items():
        flagged.append((minute, level, count))

    flagged.sort(key=lambda r: (-r[2], r[0], r[1]))

    return flagged[:50]
\end{lstlisting}
\end{minipage}

\caption{\wl{parse\_log\_window}: splitting and zero-padding timestamp fields replaces \texttt{datetime} parsing and formatting. Listing~\ref{lst:mismatch-log} shows how feedback repaired the earlier parsing error.}
\label{lst:src-parse-log-window}
\end{listing}

\section{Prompts}
\label{app:prompts}

Every call used the following system message:

\begin{lstlisting}[style=profile]
You are a Python performance optimization expert. Rewrite the given function so it runs as fast as possible while returning identical results, with the same values and the same Python types, for every input of the declared parameter types. Use only the Python standard library and NumPy. Do not use threads, processes or any other parallelism, and do not keep state between calls. If execution feedback reports an error, fix that error first. Return the complete function, with every import it needs, in a single ```python code block. Keep the same function name and signature. Do not write anything outside the code block.
\end{lstlisting}

The user message began with the function. Under P1, the profile report followed. After the first call, loop prompts also gave execution feedback. The template below shows their order:

\begin{lstlisting}[style=profile]
Optimize the following Python function for maximum performance.
```python
<the original function, or the loop's current best version>
```
Line profile of this function (Scalene, size M):
<profile table, P1 only>
Feedback on your previous attempt:
- Status: <validated, wrong_output, runtime_error, ...>
- Detail: <error message or timing result>
- Current best: <the original, or the current best's run time relative to the original>
\end{lstlisting}

\section{Model Settings}
\label{app:settings}

Table~\ref{tab:sampling} lists the models, their Ollama tags and weight precision, their reasoning modes and the sampling settings from their documentation. Settings not given in the documentation kept Ollama's defaults.

\begin{table}[!htbp]
\centering
\small
\caption{Model configurations used in all experimental conditions.}
\label{tab:sampling}
\begin{tabular}{llllp{0.42\textwidth}}
\toprule
Model & Ollama tag & Weights & Reasoning & Sampling \\
\midrule
Gemma 4 & \texttt{gemma4:26b} & Q4\_K\_M & off & temperature 1.0, top-$p$ 0.95, top-$k$ 64 \\
Muse Glimmer & \texttt{muse-glimmer:30b} & Q4\_K\_M & low & temperature 1.0, top-$p$ 0.95, top-$k$ 64 \\
Qwen3.8 & \texttt{qwen3.8:27b} & Q4\_K\_M & off & temperature 0.7, top-$p$ 0.8, top-$k$ 20, min-$p$ 0, presence penalty 1.5 \\
gpt-oss & \texttt{gpt-oss:20b} & MXFP4 & low & temperature 1.0, top-$p$ 1.0 \\
Devstral & \texttt{devstral-small-2:24b} & Q4\_K\_M & no mode & temperature 0.15 \\
GLM-4.7-Flash & \texttt{glm-4.7-flash} & Q4\_K\_M & off & temperature 1.0, top-$p$ 0.95 \\
\bottomrule
\end{tabular}
\end{table}

\FloatBarrier
\section{Significance Tests}
\label{app:tests}

Table~\ref{tab:profile-tests} lists the tests behind Figure~\ref{fig:effects}. As in the figure, F0 is measured at six calls. Each effect is computed within a model--workload pair and then averaged over pairs. The leave-one-out range is the smallest and largest estimate when any one model or workload is removed. Tables~\ref{tab:hidden-workloads} and~\ref{tab:hidden-models} split the profile effect on hidden hotspots by workload and by model. Table~\ref{tab:loo} repeats the main results with one model or one workload left out. Table~\ref{tab:repair} gives the repair rates behind Figure~\ref{fig:loop-repair}, and Table~\ref{tab:models-f0f1} the values behind Figure~\ref{fig:models}.

\begin{table}[!htbp]
\centering
\small
\caption{Effect estimates and significance tests. Speed effects are speedup ratios; correctness effects are percentage-point differences. Intervals use 5,000 bootstrap resamples of workloads. Sign-flip tests are two-sided unless marked $^\ast$; $n$ counts workloads or model--workload pairs.}
\label{tab:profile-tests}
\begin{tabular}{@{}ll rrr rr@{}}
\toprule
 & & & & & \multicolumn{2}{c}{Sign-flip $p$ (n)} \\
\cmidrule(lr){6-7}
Comparison & Workloads & Effect & 95\% interval & Leave one out & workloads & pairs \\
\midrule
\multicolumn{7}{@{}l}{\emph{Speed}} \\
P1 vs. P0, within F0 & Visible hotspot & 0.99$\times$ & 0.66--1.42 & 0.83--1.19 & 0.617 (12) & 0.967 (55) \\
P1 vs. P0, within F0 & Hidden hotspot & 1.25$\times$ & 0.81--2.01 & 0.88--1.45 & 0.273$^\ast$ (8) & 0.248$^\ast$ (29) \\
P1 vs. P0, within F1 & Visible hotspot & 0.98$\times$ & 0.86--1.10 & 0.95--1.02 & 0.846 (12) & 0.754 (67) \\
P1 vs. P0, within F1 & Hidden hotspot & 1.20$\times$ & 1.08--1.33 & 1.12--1.28 & 0.023$^\ast$ (7) & 0.032$^\ast$ (34) \\
P1 vs. P0, within F1 & Hidden, single-issue & 1.33$\times$ & 1.22--1.43 & 1.20--1.45 & 0.125 (4) & 0.031 (20) \\
P1 vs. P0, within F1 & Hidden, multi-issue & 1.04$\times$ & 0.97--1.13 & 0.88--1.12 & 0.750 (3) & 0.834 (14) \\
F1 vs. F0, six calls & Within P0 & 1.07$\times$ & 0.94--1.21 & 1.03--1.11 & 0.219 (19) & 0.376 (88) \\
F1 vs. F0, six calls & Within P1 & 1.01$\times$ & 0.87--1.19 & 0.97--1.07 & 0.910 (19) & 0.867 (87) \\
F1 vs. F0, median sample & Both profile conditions & 1.26$\times$ & 1.09--1.50 & 1.19--1.28 & $<$0.001 (19) & $<$0.001 (175) \\
\multicolumn{7}{@{}l}{\emph{Correctness}} \\
P1 vs. P0, within F0 & Visible hotspot & $-$0.1 & $-$5.5 to +5.6 & $-$1.8 to +2.4 & 0.984 (12) & 0.979 (72) \\
P1 vs. P0, within F0 & Hidden hotspot & $-$2.1 & $-$8.7 to +6.5 & $-$5.7 to $-$0.2 & 0.672 (8) & 0.654 (48) \\
P1 vs. P0, within F1 & Visible hotspot & $-$3.2 & $-$6.9 to +0.0 & $-$4.4 to $-$1.7 & 0.188 (12) & 0.120 (72) \\
P1 vs. P0, within F1 & Hidden hotspot & +1.4 & $-$3.5 to +5.6 & $-$0.0 to +3.2 & 0.781 (8) & 0.848 (48) \\
P1 vs. P0, within F1 & Hidden, single-issue & +6.9 & +5.6 to +9.7 & +3.3 to +8.3 & 0.125 (4) & 0.373 (24) \\
P1 vs. P0, within F1 & Hidden, multi-issue & $-$4.2 & $-$8.3 to +0.0 & $-$5.6 to $-$1.7 & 0.500 (4) & 0.500 (24) \\
F1 vs. F0, six calls & Within P0 & +11.2 & +3.4 to +19.5 & +8.5 to +13.2 & 0.010 (20) & $<$0.001 (120) \\
F1 vs. F0, six calls & Within P1 & +10.7 & +3.0 to +19.6 & +7.8 to +13.1 & 0.016 (20) & $<$0.001 (120) \\
F1 vs. F0, six calls & Correct: visible single-issue, P0 & +13.6 & +5.2 to +24.3 & +9.3 to +16.3 & 0.016 (8) & $<$0.001 (48) \\
F1 vs. F0, six calls & Correct: visible multi-issue, P0 & +15.7 & +7.7 to +23.7 & +11.4 to +20.9 & 0.125 (4) & 0.056 (24) \\
F1 vs. F0, six calls & Correct: hidden single-issue, P0 & $-$4.7 & $-$15.2 to +5.8 & $-$9.2 to +0.7 & 0.625 (4) & 0.468 (24) \\
F1 vs. F0, six calls & Correct: hidden multi-issue, P0 & +17.8 & $-$7.8 to +47.3 & +4.3 to +28.8 & 0.500 (4) & 0.095 (24) \\
F1 vs. F0, one sample & Correct, all & +30.8 & +22.0 to +39.8 & +28.4 to +34.2 & $<$0.001 (20) & $<$0.001 (240) \\
P1 vs. P0, within F0 & Correct, one sample (pass@1), all & +1.1 & $-$1.5 to +4.0 & +0.2 to +1.8 & 0.480 (20) & 0.503 (120) \\
\bottomrule
\end{tabular}

\end{table}

\begin{table}[!htbp]
\centering
\small
\caption{Profiling effects on hidden hotspots, by workload. Entries give geometric mean P1/P0 speedup ratios across models; parentheses count models with correct results in both conditions. Bold marks gains above 10\%, italics losses above 10\%; -- indicates no matched results.}
\label{tab:hidden-workloads}
\begin{tabular}{@{}llrr@{}}
\toprule
Workload & Issues & Best of six (F0) & Loop result (F1) \\
\midrule
\wl{feature\_transform} & multi & 0.97$\times$ (4) & 1.02$\times$ (4) \\
\wl{inventory\_report} & multi & 1.01$\times$ (1) & -- \\
\wl{parse\_log\_window} & multi & 1.10$\times$ (1) & \textbf{1.13$\times$ (5)} \\
\wl{sessionize} & multi & \emph{0.82$\times$ (4)} & 0.97$\times$ (5) \\
\wl{build\_report} & single & \textbf{1.87$\times$ (5)} & \textbf{1.34$\times$ (5)} \\
\wl{dedupe\_events} & single & \textbf{3.55$\times$ (5)} & \textbf{1.19$\times$ (6)} \\
\wl{rolling\_median} & single & \emph{0.57$\times$ (4)} & \textbf{1.41$\times$ (4)} \\
\wl{stack\_frames} & single & 1.00$\times$ (5) & \textbf{1.44$\times$ (5)} \\
\bottomrule
\end{tabular}

\end{table}

\begin{table}[!htbp]
\centering
\small
\caption{Profiling effects on hidden hotspots, by model. Entries give geometric mean P1/P0 speedup ratios across workloads; parentheses count workloads with correct results in both conditions. Bold marks gains above 10\%, italics losses above 10\%.}
\label{tab:hidden-models}
\begin{tabular}{@{}lrr@{}}
\toprule
Model & Best of six (F0) & Loop result (F1) \\
\midrule
GLM-4.7-Flash & \textbf{26.16$\times$ (3)} & \textbf{2.42$\times$ (3)} \\
Gemma 4 & \emph{0.81$\times$ (6)} & \textbf{1.56$\times$ (6)} \\
Devstral & 1.10$\times$ (1) & \textbf{1.25$\times$ (5)} \\
Muse Glimmer & 0.99$\times$ (7) & \textbf{1.12$\times$ (7)} \\
Qwen3.8 & 1.01$\times$ (6) & 0.97$\times$ (7) \\
gpt-oss & \emph{0.70$\times$ (6)} & \emph{0.88$\times$ (6)} \\
\bottomrule
\end{tabular}

\end{table}

\begin{table}[!htbp]
\centering
\small
\setlength{\tabcolsep}{4.5pt}
\caption{Main effects after omitting one model or workload; the first row uses all data. Speedups are geometric means at M over matched correct results (F0: best of six; F1: loop result). Correctness compares pass@6 with the share of correct loop results, pooling P0 and P1; differences are in percentage points. -- indicates that the omitted workload was absent from that comparison. VS/VM: visible single-/multi-issue; HS/HM: hidden single-/multi-issue.}
\label{tab:loo}
\begin{tabular}{@{}l rrr rrr rrr rrr@{}}
\toprule
 & \multicolumn{3}{c}{Profile effect: speed} & \multicolumn{9}{c}{Feedback effect (F1 vs.\ F0)} \\
\cmidrule(lr){5-13}
 & \multicolumn{3}{c}{F1, hidden hotspots} & \multicolumn{3}{c}{Correct (\%)} & \multicolumn{3}{c}{Speed, P0} & \multicolumn{3}{c}{Speed, P1} \\
\cmidrule(lr){2-4}\cmidrule(lr){5-7}\cmidrule(lr){8-10}\cmidrule(l){11-13}
Left out & P0 & P1 & P1/P0 & F0 & F1 & F1$-$F0 & F0 & F1 & F1/F0 & F0 & F1 & F1/F0 \\
\midrule
None (all data) & 18.17 & 21.81 & 1.20$\times$ & 70.3 & 81.2 & +11.0 & 28.54 & 30.46 & 1.07$\times$ & 31.72 & 32.13 & 1.01$\times$ \\
\midrule \multicolumn{13}{@{}l}{\emph{One model left out}} \\
Devstral & 22.83 & 27.23 & 1.19$\times$ & 75.9 & 84.2 & +8.2 & 31.96 & 34.31 & 1.07$\times$ & 34.59 & 35.25 & 1.02$\times$ \\
Gemma 4 & 19.72 & 22.39 & 1.14$\times$ & 66.7 & 79.8 & +13.2 & 27.75 & 30.66 & 1.11$\times$ & 31.34 & 31.12 & 0.99$\times$ \\
GLM-4.7-Flash & 17.17 & 19.26 & 1.12$\times$ & 75.2 & 85.5 & +10.3 & 30.09 & 31.55 & 1.05$\times$ & 35.62 & 35.99 & 1.01$\times$ \\
gpt-oss & 16.52 & 21.19 & 1.28$\times$ & 69.1 & 80.8 & +11.7 & 25.61 & 27.96 & 1.09$\times$ & 29.09 & 28.88 & 0.99$\times$ \\
Muse Glimmer & 16.43 & 20.09 & 1.22$\times$ & 67.0 & 78.7 & +11.7 & 26.24 & 27.73 & 1.06$\times$ & 29.69 & 29.65 & 1.00$\times$ \\
Qwen3.8 & 17.00 & 21.59 & 1.27$\times$ & 67.7 & 78.5 & +10.8 & 29.69 & 30.60 & 1.03$\times$ & 30.02 & 31.99 & 1.07$\times$ \\
\midrule \multicolumn{13}{@{}l}{\emph{One workload left out}} \\
\wl{bubble\_sort} (VS) & -- & -- & -- & 68.7 & 80.3 & +11.5 & 22.47 & 24.81 & 1.10$\times$ & 27.96 & 27.15 & 0.97$\times$ \\
\wl{fibonacci\_sum} (VS) & -- & -- & -- & 69.6 & 80.6 & +10.9 & 16.92 & 17.92 & 1.06$\times$ & 20.30 & 20.75 & 1.02$\times$ \\
\wl{matrix\_multiply} (VS) & -- & -- & -- & 68.7 & 80.3 & +11.6 & 25.42 & 27.27 & 1.07$\times$ & 28.43 & 28.83 & 1.01$\times$ \\
\wl{monte\_carlo\_pi} (VS) & -- & -- & -- & 71.6 & 81.1 & +9.5 & 31.69 & 33.82 & 1.07$\times$ & 36.67 & 37.11 & 1.01$\times$ \\
\wl{naive\_string\_search} (VS) & -- & -- & -- & 70.1 & 80.3 & +10.1 & 28.71 & 29.78 & 1.04$\times$ & 28.88 & 30.44 & 1.05$\times$ \\
\wl{prime\_sieve} (VS) & -- & -- & -- & 69.2 & 80.6 & +11.3 & 24.74 & 26.58 & 1.07$\times$ & 25.98 & 26.54 & 1.02$\times$ \\
\wl{repeated\_hashing} (VS) & -- & -- & -- & 68.9 & 80.3 & +11.3 & 36.42 & 39.21 & 1.08$\times$ & 40.94 & 41.52 & 1.01$\times$ \\
\wl{sum\_of\_squares} (VS) & -- & -- & -- & 70.3 & 81.3 & +11.0 & 32.44 & 34.63 & 1.07$\times$ & 37.58 & 38.02 & 1.01$\times$ \\
\wl{data\_pipeline} (VM) & -- & -- & -- & 72.9 & 82.9 & +10.0 & 30.67 & 32.64 & 1.06$\times$ & 32.66 & 33.09 & 1.01$\times$ \\
\wl{graph\_bfs\_paths} (VM) & -- & -- & -- & 69.7 & 81.0 & +11.3 & 34.09 & 36.56 & 1.07$\times$ & 38.21 & 38.72 & 1.01$\times$ \\
\wl{matrix\_stats} (VM) & -- & -- & -- & 69.1 & 80.6 & +11.4 & 32.14 & 34.37 & 1.07$\times$ & 36.08 & 37.15 & 1.03$\times$ \\
\wl{particle\_simulation} (VM) & -- & -- & -- & 70.5 & 81.0 & +10.5 & 29.03 & 31.06 & 1.07$\times$ & 32.33 & 32.53 & 1.01$\times$ \\
\wl{build\_report} (HS) & 16.44 & 19.36 & 1.18$\times$ & 69.4 & 81.0 & +11.6 & 29.14 & 30.34 & 1.04$\times$ & 31.38 & 31.63 & 1.01$\times$ \\
\wl{dedupe\_events} (HS) & 9.47 & 11.40 & 1.20$\times$ & 69.4 & 80.4 & +11.0 & 24.43 & 25.33 & 1.04$\times$ & 26.31 & 27.38 & 1.04$\times$ \\
\wl{rolling\_median} (HS) & 20.52 & 24.12 & 1.18$\times$ & 70.7 & 82.3 & +11.6 & 30.60 & 32.61 & 1.07$\times$ & 35.14 & 33.95 & 0.97$\times$ \\
\wl{stack\_frames} (HS) & 14.41 & 16.75 & 1.16$\times$ & 69.2 & 81.3 & +12.1 & 27.03 & 28.98 & 1.07$\times$ & 28.33 & 28.67 & 1.01$\times$ \\
\wl{feature\_transform} (HM) & 22.06 & 27.08 & 1.23$\times$ & 70.8 & 82.0 & +11.2 & 31.24 & 33.46 & 1.07$\times$ & 34.91 & 35.43 & 1.01$\times$ \\
\wl{inventory\_report} (HM) & -- & -- & -- & 73.2 & 85.5 & +12.4 & -- & -- & -- & -- & -- & -- \\
\wl{parse\_log\_window} (HM) & 24.44 & 29.67 & 1.21$\times$ & 72.9 & 81.1 & +8.3 & 29.66 & 31.67 & 1.07$\times$ & 32.99 & 33.45 & 1.01$\times$ \\
\wl{sessionize} (HM) & 25.47 & 31.73 & 1.25$\times$ & 70.4 & 81.3 & +10.9 & 32.32 & 35.30 & 1.09$\times$ & 35.34 & 35.74 & 1.01$\times$ \\
\bottomrule
\end{tabular}

\end{table}

\begin{table}[!htbp]
\centering
\small
\caption{Valid rewrites on the call after a failure, in percent, by workload type and previous failure. \emph{Other} includes static-check failures and timeouts. \emph{Failed calls} counts failures followed by another call.}
\label{tab:repair}
\begin{tabular}{@{}l rrr rrr r@{}}
\toprule
 & \multicolumn{3}{c}{After any failed call} & \multicolumn{3}{c}{By previous outcome (P0 and P1)} & \\
\cmidrule(lr){2-4}\cmidrule(lr){5-7}
Workload type & P0 & P1 & Both & Wrong output & Runtime error & Other & Failed calls \\
\midrule
Visible, single-issue & 54 & 50 & 52 & 49 & 65 & 60 & 344 \\
Visible, multi-issue & 28 & 29 & 29 & 29 & 24 & 47 & 357 \\
Hidden, single-issue & 32 & 38 & 35 & 58 & 14 & 25 & 214 \\
Hidden, multi-issue & 23 & 20 & 21 & 24 & 13 & 31 & 475 \\
\midrule
All & 33 & 33 & 33 & 36 & 25 & 37 & 1390 \\
\bottomrule
\end{tabular}

\end{table}

\begin{table}[!htbp]
\centering
\small
\caption{Model results at six calls, corresponding to Figure~\ref{fig:models}. Correctness uses pass@6 for F0 and the share of correct loop results for F1. Speedups are geometric means at M for the best of six samples and loop results over the $n$ workloads with correct results in both conditions.}
\label{tab:models-f0f1}
\begin{tabular}{@{}l rrrrrr rrrrrr@{}}
\toprule
 & \multicolumn{6}{c}{Without a profile (P0)} & \multicolumn{6}{c}{With a profile (P1)} \\
\cmidrule(lr){2-7}\cmidrule(l){8-13}
 & \multicolumn{2}{c}{Correct (\%)} & & \multicolumn{3}{c}{Speedup at M} & \multicolumn{2}{c}{Correct (\%)} & & \multicolumn{3}{c}{Speedup at M} \\
\cmidrule(lr){2-3}\cmidrule(lr){5-7}\cmidrule(lr){8-9}\cmidrule(l){11-13}
Model & F0 & F1 & $n$ & F0 & F1 & F1/F0 & F0 & F1 & $n$ & F0 & F1 & F1/F0 \\
\midrule
Gemma 4 & 87 & 88 & 17 & 32.1 & 29.6 & 0.92$\times$ & 90 & 88 & 18 & 33.2 & 36.3 & 1.09$\times$ \\
Muse Glimmer & 88 & 95 & 17 & 40.5 & 45.1 & 1.11$\times$ & 85 & 93 & 17 & 41.6 & 44.7 & 1.07$\times$ \\
Qwen3.8 & 81 & 95 & 17 & 24.2 & 29.9 & 1.24$\times$ & 85 & 95 & 17 & 39.8 & 32.7 & 0.82$\times$ \\
gpt-oss & 78 & 83 & 16 & 46.4 & 44.8 & 0.96$\times$ & 74 & 83 & 15 & 48.1 & 53.6 & 1.12$\times$ \\
Devstral & 42 & 67 & 9 & 10.6 & 10.7 & 1.01$\times$ & 42 & 67 & 9 & 15.0 & 14.4 & 0.96$\times$ \\
GLM-4.7-Flash & 49 & 63 & 12 & 20.4 & 24.4 & 1.19$\times$ & 43 & 57 & 11 & 14.3 & 14.7 & 1.03$\times$ \\
\bottomrule
\end{tabular}

\end{table}

\FloatBarrier
\section{Results per Workload}
\label{app:results}

Table~\ref{tab:results} reports correctness and speed for each workload. The set of models can differ between columns, so ratios of its columns can differ from the paired effects in Section~\ref{sec:profile}.

\begin{table}[!htbp]
\centering
\small
\caption{Correctness and speed by workload. Pass@1 pools P0 and P1. Speedups at M are geometric means across models with correct results; model sets can differ between columns. -- indicates no correct result. VS/VM: visible single-/multi-issue; HS/HM: hidden single-/multi-issue.}
\label{tab:results}
\begin{tabular}{@{}ll r rr rr rr rr@{}}
\toprule
 & & \multicolumn{5}{c}{Correct (\%)} & \multicolumn{4}{c}{Speedup at M} \\
\cmidrule(lr){3-7}\cmidrule(l){8-11}
 & & F0 & \multicolumn{2}{c}{F0: pass@6} & \multicolumn{2}{c}{F1: loop} & \multicolumn{2}{c}{F0: best of six} & \multicolumn{2}{c}{F1: loop} \\
\cmidrule(lr){4-5}\cmidrule(lr){6-7}\cmidrule(lr){8-9}\cmidrule(l){10-11}
Workload & Type & pass@1 & P0 & P1 & P0 & P1 & P0 & P1 & P0 & P1 \\
\midrule
\wl{fibonacci\_sum} & VS & 55 & 90 & 74 & 100 & 89 & 36,103 & 47,780 & 42,984 & 42,124 \\
\wl{bubble\_sort} & VS & 89 & 99 & 99 & 100 & 100 & 751 & 175 & 504 & 313 \\
\wl{prime\_sieve} & VS & 60 & 81 & 99 & 100 & 89 & 305 & 471 & 318 & 424 \\
\wl{matrix\_multiply} & VS & 93 & 100 & 100 & 100 & 100 & 139 & 139 & 138 & 139 \\
\wl{naive\_string\_search} & VS & 49 & 79 & 67 & 100 & 100 & 25.9 & 222 & 23.6 & 18.8 \\
\wl{particle\_simulation} & VM & 49 & 67 & 67 & 89 & 83 & 19.9 & 21.3 & 16.6 & 21.5 \\
\wl{matrix\_stats} & VM & 76 & 92 & 92 & 94 & 94 & 5.63 & 5.57 & 5.85 & 4.54 \\
\wl{sum\_of\_squares} & VS & 47 & 63 & 78 & 78 & 83 & 1.94 & 1.97 & 2.02 & 2.03 \\
\wl{graph\_bfs\_paths} & VM & 58 & 82 & 82 & 94 & 78 & 1.50 & 1.50 & 1.43 & 1.47 \\
\wl{monte\_carlo\_pi} & VS & 14 & 40 & 50 & 83 & 83 & 1.47 & 1.56 & 1.64 & 1.69 \\
\wl{data\_pipeline} & VM & 5 & 25 & 16 & 50 & 50 & 1.47 & 2.57 & 1.64 & 1.84 \\
\wl{repeated\_hashing} & VS & 82 & 99 & 92 & 100 & 100 & 1.02 & 1.01 & 0.97 & 1.01 \\
\wl{dedupe\_events} & HS & 72 & 92 & 82 & 94 & 100 & 239 & 683 & 380 & 451 \\
\wl{stack\_frames} & HS & 76 & 98 & 83 & 78 & 83 & 84.0 & 203 & 69.8 & 115 \\
\wl{inventory\_report} & HM & 4 & 15 & 15 & 0 & 0 & 72.9 & 73.2 & -- & -- \\
\wl{build\_report} & HS & 63 & 74 & 98 & 83 & 89 & 20.2 & 36.7 & 32.5 & 39.8 \\
\wl{rolling\_median} & HS & 46 & 65 & 58 & 56 & 67 & 6.61 & 3.80 & 7.29 & 8.87 \\
\wl{feature\_transform} & HM & 31 & 58 & 63 & 72 & 61 & 4.27 & 4.25 & 4.28 & 4.28 \\
\wl{sessionize} & HM & 33 & 70 & 65 & 83 & 78 & 3.62 & 3.38 & 2.15 & 2.48 \\
\wl{parse\_log\_window} & HM & 10 & 25 & 17 & 83 & 83 & 0.87 & 1.09 & 3.25 & 3.66 \\
\bottomrule
\end{tabular}

\end{table}

\FloatBarrier
\needspace{0.45\textheight}%
\section{Additional Listings}
\label{app:listings}

\begin{listing}[!htbp]
\begin{minipage}[t]{0.32\textwidth}
\textbf{(a) original and its profile}
\begin{lstlisting}[style=code,basicstyle=\tiny\ttfamily]
def build_report(rows: list[tuple[str, int, float]]) -> str:
    state = {"text": "", "count": 0, "total": 0.0}
    for name, qty, price in rows:
        state["count"] += 1
        state["total"] += qty * price
        state["text"] += f"{name:<12}{qty:>6}{price:>10.2f}\n"
    header = ""
    for column in ("item", "qty", "price"):
        for ch in column:
            header += ch.upper()
        header += "\t"
    return header.rstrip("\t") + "\n" + state["text"] + f"rows={state['count']} total={state['total']:.2f}"
\end{lstlisting}
\begin{lstlisting}[style=profile]
Line | Python % | Native % | System % | Alloc MB | Copy MB/s | Code
6 | 15.8 | 1.0 | 83.3 | 0 | 2403 | state["text"] += f"{name:<12}{qty:>6}{price:>10.2f}\n"
\end{lstlisting}
\end{minipage}\hfill
\begin{minipage}[t]{0.32\textwidth}
\textbf{(b) call 1: 38.8$\times$, and its new profile}
\begin{lstlisting}[style=code,basicstyle=\tiny\ttfamily]
def build_report(rows: list[tuple[str, int, float]]) -> str:
    count = 0
    total = 0.0
    parts = []
    append = parts.append

    for name, qty, price in rows:
        count += 1
        total += qty * price
        # local formatting is faster than repeated dict lookups
        append(f"{name:<12}{qty:>6}{price:>10.2f}\n")

    header = "ITEM\tQTY\tPRICE"
    text = "".join(parts)
    return f"{header}\n{text}rows={count} total={total:.2f}"
\end{lstlisting}
\begin{lstlisting}[style=profile]
Line | Python % | Native % | System % | Alloc MB | Copy MB/s | Code
11 | 83.9 | 6.5 | 8.2 | 10 | 5 | append(f"{name:<12}{qty:>6}{price:>10.2f}\n")
14 | 0.6 | 0.2 | 0.5 | 0 | 0 | text = "".join(parts)
\end{lstlisting}
\end{minipage}\hfill
\begin{minipage}[t]{0.32\textwidth}
\textbf{(c) call 2: 63.5$\times$}
\begin{lstlisting}[style=code,basicstyle=\tiny\ttfamily]
import numpy as np

def build_report(rows: list[tuple[str, int, float]]) -> str:
    if not rows:
        header = "ITEM\tQTY\tPRICE"
        return f"{header}\nrows=0 total=0.00"

    # NumPy fast aggregation for the numeric part
    # unpack with a single Python scan, then let NumPy do the work
    qty_arr = np.fromiter((r[1] for r in rows), dtype=np.int64, count=len(rows))
    price_arr = np.fromiter((r[2] for r in rows), dtype=np.float64, count=len(rows))
    total = float(np.dot(qty_arr, price_arr))
    count = len(rows)

    # Local bindings for the hot loop
    parts = []
    app = parts.append
    # %-formatting is a C implementation and avoids the f-string overhead
    fmt = "%-12s%6d%10.2f\n"
    for name, qty, price in rows:
        app(fmt % (name, qty, price))

    header = "ITEM\tQTY\tPRICE"
    text = "".join(parts)
    return f"{header}\n{text}rows={count} total={total:.2f}"
\end{lstlisting}
\end{minipage}

\caption{Profile-guided improvements to \wl{build\_report} (Muse Glimmer, P1F1). (a) String appending dominates the original. (b) Joining collected lines removes repeated copying; formatting becomes the main cost. (c) Call~2 changes the formatting and numeric aggregation. Speedups use final measurements.}
\label{lst:loop-example}
\end{listing}

\begin{listing}[!htbp]
\begin{minipage}[t]{0.32\textwidth}
\textbf{(a) original and its profile}
\begin{lstlisting}[style=code,basicstyle=\tiny\ttfamily]
def rolling_median(values: list[float], window: int) -> list[float]:
    def median(xs):
        s = sorted(xs)
        mid = len(s) // 2
        if len(s) % 2 == 1:
            return s[mid]
        return (s[mid - 1] + s[mid]) / 2.0

    medians = []
    for i in range(len(values) - window + 1):
        medians.append(median(values[i:i + window]))
    kernel = [0.25, 0.5, 0.25]
    smoothed = []
    for i in range(len(medians)):
        acc = 0.0
        for k in range(len(kernel)):
            j = min(max(i + k - 1, 0), len(medians) - 1)
            acc += kernel[k] * medians[j]
        smoothed.append(acc)
    return smoothed
\end{lstlisting}
\begin{lstlisting}[style=profile]
Line | Python % | Native % | System % | Alloc MB | Copy MB/s | Code
3 | 77.5 | 5.9 | 6.0 | 0 | 547 | s = sorted(xs)
11 | 3.7 | 0.1 | 0.5 | 0 | 0 | medians.append(median(values[i:i + window]))
17 | 4.5 | 0.2 | 0.4 | 0 | 0 | j = min(max(i + k - 1, 0), len(medians) - 1)
\end{lstlisting}
\end{minipage}\hfill
\begin{minipage}[t]{0.32\textwidth}
\textbf{(b) call 1: 4.7$\times$, and its new profile}
\begin{lstlisting}[style=code,basicstyle=\tiny\ttfamily]
import numpy as np

def rolling_median(values: list[float], window: int) -> list[float]:
    n = len(values)
    if window <= 0 or n < window:
        return []
    arr = np.asarray(values, dtype=np.float64)
    # sliding windows, fast C implementation
    try:
        windows = np.lib.stride_tricks.sliding_window_view(arr, window)
    except AttributeError:  # fallback for very old numpy
        windows = np.stack([arr[i:i+window] for i in range(n - window + 1)])
    medians = np.median(windows, axis=1)
    # smooth with [0.25, 0.5, 0.25] using edge replication
    padded = np.pad(medians, (1, 1), mode='edge')
    smoothed = 0.25 * padded[:-2] + 0.5 * padded[1:-1] + 0.25 * padded[2:]
    return smoothed.tolist()
\end{lstlisting}
\begin{lstlisting}[style=profile]
Line | Python % | Native % | System % | Alloc MB | Copy MB/s | Code
13 | 4.1 | 71.7 | 22.6 | 1482 | 459 | medians = np.median(windows, axis=1)
\end{lstlisting}
\end{minipage}\hfill
\begin{minipage}[t]{0.32\textwidth}
\textbf{(c) call 2: 16.4$\times$}
\begin{lstlisting}[style=code,basicstyle=\tiny\ttfamily]
import numpy as np

def rolling_median(values: list[float], window: int) -> list[float]:
    n = len(values)
    if window <= 0 or n < window:
        return []
    arr = np.asarray(values, dtype=np.float64)
    # sliding windows as a view, no copy
    try:
        windows = np.lib.stride_tricks.sliding_window_view(arr, window)
    except AttributeError:
        windows = np.stack([arr[i:i+window] for i in range(n - window + 1)])
    # fast median via partition instead of full sort
    k = window
    mid = k // 2
    part = np.partition(windows, mid, axis=1)
    if k & 1:
        medians = part[:, mid]
    else:
        medians = (part[:, mid - 1] + part[:, mid]) * 0.5
    # smooth with [0.25, 0.5, 0.25] using edge replication
    # pad once, then linear combination in C
    padded = np.pad(medians, (1, 1), mode='edge')
    smoothed = 0.25 * padded[:-2] + 0.5 * padded[1:-1] + 0.25 * padded[2:]
    return smoothed.tolist()
\end{lstlisting}
\end{minipage}

\caption{Profile-guided improvements to \wl{rolling\_median} (Muse Glimmer, P1F1). (a) Sorting dominates the original. (b) Call~1 uses \texttt{np.median}, which becomes the main cost. (c) Call~2 uses \texttt{np.partition} to select middle values. Speedups were measured during generation.}
\label{lst:loop-example-rolling}
\end{listing}

\begin{listing}[!htbp]
\centering
\begin{minipage}{0.6\textwidth}
\begin{lstlisting}[style=code]
import numpy as np

def monte_carlo_pi(xs: list[float], ys: list[float]) -> float:
    """
    Optimized version of monte_carlo_pi using NumPy vectorization.
    """
    if not xs:
        return 0.0
    
    # Convert to numpy arrays for vectorized arithmetic
    x_arr = np.array(xs)
    y_arr = np.array(ys)
    
    # Calculate squared distances: x^2 + y^2
    # Using np.dot or direct squaring is highly optimized in NumPy
    dist_sq = x_arr**2 + y_arr**2
    
    # Count how many points fall within the unit circle (distance^2 <= 1.0)
    inside = np.count_nonzero(dist_sq <= 1.0)
    
    # Calculate the ratio and round to 5 decimal places
    return round(4.0 * inside / len(xs), 5)
\end{lstlisting}
\begin{lstlisting}[style=profile]
wrong output on the main benchmark input (a large generated input). Expected: 3.14208 Got: a value of type numpy.float64
\end{lstlisting}

\end{minipage}
\caption{Return-type failure in a Gemma~4 rewrite of \wl{monte\_carlo\_pi}: the value is correct, but line~22 returns \texttt{numpy.float64} instead of Python \texttt{float}.}
\label{lst:type-failure}
\end{listing}

\end{document}